\documentclass[aps,prx,reprint,longbibliography,onecolumn]{revtex4-2}

\usepackage[T1]{fontenc}
\usepackage{amsmath,amssymb,amsthm,bm}
\usepackage{graphicx}
\usepackage{tikz}
\usepackage[colorlinks=true,allcolors=blue!60!black]{hyperref}
\usepackage{physics}
\usepackage{graphicx}
\usepackage{color}
\usepackage{hyperref}
\usepackage{url}

\allowdisplaybreaks[1]

\newtheorem{theorem}{Theorem}
\newtheorem{lemma}{Lemma}

\newtheorem{definition}{Definition}
\newtheorem{proposition}{Proposition}

\newcommand{\Wg}{\mathrm{Wg}}

\newcommand{\id}{\mathbb{I}}
\newcommand{\F}{\mathbb{F}}
\newcommand{\Cl}{\mathrm{Cl}}
\newcommand{\U}{\mathrm{U}}
\newcommand{\supp}{\mathrm{supp}}
\newcommand{\Span}{\operatorname{span}}
\newcommand{\wt}{\operatorname{wt}}
\newcommand{\cO}{\mathcal{O}}

\newcommand{\cket}[1]{\vert #1 )}
\newcommand{\cbra}[1]{( #1 \vert}
\newcommand{\cbraket}[2]{( #1 \vert #2 )}
\newcommand{\cketbra}[2]{\vert #1 )\!( #2 \vert}

\begin{document}

\title{Unitary Designs with Optimal Non-Clifford Resources and Depth}

\author{Guoding Liu}
\email{lgd22@mails.tsinghua.edu.cn}
\affiliation{Center for Quantum Information, Institute for Interdisciplinary Information Sciences, Tsinghua University, Beijing, 100084 China}

\begin{abstract}
The wide applications of random quantum circuits motivate efficient constructions of unitary designs. Since non-Clifford gates are costly in fault-tolerant quantum computing, minimizing magic cost is crucial. In this work, we break the $\widetilde{\Omega}(nk)$ barrier of random $t$-doped Clifford circuits by designing a diagonal phase sampler that converts an $n$-qubit Clifford $k$-design into a relative-error approximate unitary $k$-design using $\cO(n)$ $T$ gates, even when $k$ grows linearly with $n$. A matching $\Omega(n)$ lower bound for adaptive Clifford+$T$ circuits at $k \ge 4$ proves this $T$-gate count is optimal. Combined with the gluing lemma, this yields a quadruply optimal 1D unitary $k$-design with depth $\cO(k + \log(n/\varepsilon))$ and $\cO(n)$ $T$ gates.
\end{abstract}

\maketitle

\section{Introduction}
Random quantum circuits and Haar-random unitaries are central tools across quantum information science and many-body physics, with applications ranging from benchmarking~\cite{Elben2023toolbox,helsen2022general}, learning~\cite{huang2020shadow}, and cryptography~\cite{Ji2018Pseudorandom} to quantum scrambling and chaos~\cite{Nahum2017Random,Nahum2018randomness}. Because exact Haar sampling requires exponential resources, practical applications rely on approximate unitary $k$-designs, which reproduce the first $k$ moments of the Haar distribution. Among the standard notions of approximation for experiments with forward access to a unitary, relative-error unitary $k$-designs provide the strongest guarantee: they are indistinguishable from Haar-random unitaries under any experiment making up to $k$ queries, even with adaptive control and arbitrary ancillas. Constructing relative-error unitary $k$-designs with minimal circuit resources has therefore been a major focus, with recent progress achieving optimal logarithmic circuit depth in the qubit number $n$ via local patching and gluing~\cite{Schuster2025Gluing,laracuente2024approximateunitarykdesignsshallow}. More recently, Li~\cite{li2026unstructuredrandomcircuitsform} proved that one-dimensional brickwork circuits composed of independent Haar-random two-qubit gates achieve the optimal depth $\Theta(k+\log(n/\varepsilon))$.

In fault-tolerant quantum computing, however, circuit depth captures only part of the cost. Clifford operations can be implemented transversally in many stabilizer codes, whereas non-Clifford operations such as $T$ gates typically rely on costly magic-state distillation. Since the multiqubit Clifford group forms an exact unitary $3$-design~\cite{Zhu2017Clifford,Webb2016Clifford3design}, a natural question is how many non-Clifford gates are required to generate unitary $k$-designs for $k\geq 4$. Previous studies have focused mainly on $t$-doped Clifford circuits, in which single-qubit non-Clifford gates are interleaved with global random Clifford layers. For fixed $k$ and $\varepsilon$, a number of non-Clifford gates independent of $n$ suffices to achieve small additive error~\cite{Haferkamp2023Efficient}, even against adaptive distinguishers~\cite{Bittel2026Adaptively}. Achieving small relative error is considerably more demanding. While a linear number of non-Clifford gates suffices at $k=4$~\cite{Leone2021quantumchaosis,Haferkamp2023Efficient}, Leone \emph{et al.}~\cite{Leone2026NonClifford} proved that randomly doped Clifford circuits require $\widetilde{\Omega}(nk)$ non-Clifford gates to form relative-error unitary $k$-designs for $k=\cO(n)$. Intuitively, a small fraction of nearly Clifford circuits can make certain measurement outcomes differ a lot from those of Haar-random circuits. Keeping the relative error small therefore requires a large number of non-Clifford gates to make such circuits sufficiently rare. In parallel, Zhang \emph{et al.}~\cite{Zhang2026magic} introduced magic-augmented Clifford circuits, and Liu and Helsen~\cite{liu2026almostquadruplyoptimalunitary} combined this architecture with a local-to-global reduction and gluing to construct almost quadruply optimal one-dimensional unitary $k$-designs with depth $\cO(k\log k+\log(n/\varepsilon))$ and $\cO(nk)$ $T$ gates. These results leave open the question of whether the $nk$ scaling of the non-Clifford cost is fundamental to relative-error unitary $k$-designs or can be improved through a more structured circuit architecture.

In this work, we break the $nk$ barrier by showing that the dependence of the non-Clifford cost on $k$ can be eliminated entirely. Specifically, we establish that the optimal $T$-gate count for generating relative-error approximate unitary $k$-designs is $\Theta(n)$ for $4\leq k\leq cn$, where $c>0$ is a constant. To bypass the limitation of $t$-doped Clifford circuits, we adopt the magic-augmented architecture of Refs.~\cite{Zhang2026magic,liu2026almostquadruplyoptimalunitary}, flanking a global Clifford $k$-design with disjoint local blocks of size $\Theta(k)$, and design a structured diagonal phase sampler built from random linear basis changes, parallel controlled-$S$ and Toffoli gates, and random $CZ$ layers. By applying this sampler in two complementary bases followed by local Clifford averaging in each block, we exponentially suppress every non-permutation element of the Clifford commutant using only a constant number of non-Clifford gates per qubit. Each local block acts on $\Theta(k)$ qubits and requires only $\cO(k)$ $T$ gates. Consequently, running $\cO(n/k)$ such blocks in parallel converts an $n$-qubit Clifford $k$-design into a relative-error approximate unitary $k$-design with error $2^{-\Omega(n)}$, at an additional cost of $\cO(n)$ $T$ gates, $\cO(nk)$ elementary gates, and $\cO(k)$ one-dimensional nearest-neighbor depth, without ancillas.

We also prove a matching $\Omega(n)$ lower bound on the expected $T$-gate count for any relative-error approximate unitary $k$-design with $k \ge 4$, using fourth moments and stabilizer nullity~\cite{Beverland2020nonClifford}. This lower bound holds for arbitrary adaptive Clifford+$T$ circuits with unlimited stabilizer ancillas and mid-circuit Pauli measurements, establishing that a linear $T$-gate count is optimal. Finally, combining our conversion with the gluing lemma~\cite{Schuster2025Gluing} yields an ancilla-free $\varepsilon$-relative-error approximate unitary $k$-design on an $n$-qubit 1D line whenever $k + \log(n/\varepsilon) \le cn$, achieving depth $\cO(k + \log(n/\varepsilon))$, elementary gate count $\cO(n[k + \log(n/\varepsilon)])$, and $T$-gate count $\cO(n)$. This simultaneously attains optimal circuit depth $\Omega(k + \log(n/\varepsilon))$~\cite{cui2025unitarydesignsnearlyoptimal} in all three parameters and optimal $T$-gate count, yielding a quadruply optimal one-dimensional unitary $k$-design.

\section{Preliminaries}\label{sec:prelim}
In this section, we introduce the notation and necessary mathematical preliminaries. The local dimension considered in this work is always $2$, and all logarithms are base $2$. We use $n$ to denote the total number of qubits in the system, $\xi$ to denote the block size of the smallest overlapping regions of the (Clifford) unitaries, and $\ell$ to denote the size of the smallest disjoint subsystem that the diagonal unitaries act on. We also use $d$ to denote the system dimension, and set $d_{\xi} = 2^{\xi}$ and $d_{\ell} = 2^{\ell}$. The Hilbert space of a system is denoted as $\mathcal{H}$. For vector $u\in\mathbb F_2^m$, we write $|u|$ for its Hamming weight and $\mathbf{1}\in\mathbb F_2^m$ for the all-ones vector.

\subsection{Twirls and relative-error designs}
Let $\mathcal E$ be an ensemble of unitaries on $n$ qubits and let $k\ge 1$. Its $k$-th moment channel, or $k$-fold twirling channel, is defined as
\begin{equation}
\label{eq:twirl}
\Phi^{(k)}_{\mathcal E}(X)=\mathbb E_{U\sim\mathcal E}\bigl[U^{\otimes k}X(U^\dagger)^{\otimes k}\bigr].
\end{equation}
We write $\Phi^{(k)}_{H}$ and $\Phi^{(k)}_{C}$ for the twirls of the Haar measure and of the uniform distribution on the $n$-qubit Clifford group $\mathrm{Cl}_n$. The twirling channel is a classical mixing of unitary channels and hence is a unital quantum channel satisfying $\Phi^{(k)}_{\mathcal E}(I) = I$. We call $\mathcal E$ an exact unitary $k$-design when $\Phi^{(k)}_{\mathcal E}=\Phi^{(k)}_{H}$. The multiqubit Clifford group is an exact unitary $3$-design~\cite{Zhu2017Clifford}. An ensemble $\mathcal{E}$ forms an approximate unitary $k$-design if its $k$-fold twirling channel is close to that of the Haar random ensemble. In this work, we consider the following relative-error approximate unitary $k$-design, which defines the distance between two twirling channels via the completely positive order.
\begin{definition}[Relative-error unitary design]
We call $\mathcal E$ an $\varepsilon$-relative-error approximate unitary $k$-design when
\begin{equation}
\label{eq:relative-design}
(1-\varepsilon)\Phi^{(k)}_{H}\preceq\Phi^{(k)}_{\mathcal E}\preceq(1+\varepsilon)\Phi^{(k)}_{H},
\end{equation}
where $A\preceq B$ means that $B-A$ is completely positive.
\end{definition}
The relative-error approximate $k$-design implies an indistinguishable measurement result if the circuit only queries the ensemble at most $ k$ times compared to the Haar case, even if the query is adaptive and assisted by arbitrary ancillas.

A sufficient condition for $\mathcal{E}$ to form an $n$-qubit $\varepsilon$-relative-error approximate unitary $k$-design is to bound the operator norm of the Choi-state difference~\cite{Schuster2025Gluing}. When $2^n\geq k^3$,
\begin{equation}\label{eq:epr_norm}
\frac{2^{2nk}}{k!}(1+\frac{k^2}{2^{n+1}}) \Vert[ (\Phi^{(k)}_{\mathcal{E}}-\Phi^{(k)}_{H})\otimes \id] (P^{EPR})\Vert_{\infty}\leq \varepsilon,
\end{equation}
where
\begin{equation}
P^{EPR} = \left(\frac{1}{2}\sum_{i,j\in \{0, 1\}}\ketbra{ii}{jj}\right)^{\otimes nk}.
\end{equation}

\subsection{The Clifford commutant theory}
We first introduce the Haar Weingarten calculus as a preliminary step. The $k$-fold twirling channel for the Haar random ensemble $\Phi_H^{(k)}$ can be explicitly represented with the symmetric group $S_k$.  For $\pi\in S_k$, define the permutation operator $T_\pi$ on $\mathcal{H}^{\otimes k}$ by
\begin{equation}
T_\pi\left(\ket{v_1}\otimes\cdots\otimes\ket{v_k}\right):=\ket{v_{\pi^{-1}(1)}}\otimes\cdots\otimes\ket{v_{\pi^{-1}(k)}}.
\end{equation}
Schur-Weyl duality ensures that the commutant of the $U^{\otimes k}$ action is spanned by a linearly independent set $\{T_\pi:\pi\in S_k\}$ when the dimension $d\geq k$.
\begin{equation}
\mathrm{Com}(\U(d)^{\otimes k}) = \{X, XU^{\otimes k} = U^{\otimes k}X, \forall U\in \U(d)\} = \Span\{T_\pi: \pi\in S_k\}.
\end{equation}
This allows us to expand $\Phi_H^{(k)}$ in the basis of $\{T_\pi: \pi\in S_k\}$, where the coefficient is determined by the Weingarten matrix.

The Haar Gram matrix is
\begin{equation}\label{eq:prelim-haar-gram}
G_H(T_\pi,T_\sigma):=\Tr\left(T_\pi^\dagger T_\sigma\right)=d^{c(\pi^{-1}\sigma)},
\end{equation}
where $d$ is the Hilbert-space dimension under discussion and $c(\tau)$ is the number of cycles of $\tau\in S_k$. The Haar Weingarten matrix is the inverse Gram matrix:
\begin{equation}
\Wg(T_\pi,T_\sigma):=\left(G_H^{-1}\right)(T_\pi,T_\sigma).
\end{equation}
For simplicity, one also writes $G_H(\pi,\sigma) = G_H(T_\pi,T_\sigma)$ and $\Wg(\pi,\sigma) = \Wg(T_\pi,T_\sigma)$. It is easy to verify that $\Wg(\pi,\sigma)$ depends only on $\pi^{-1}\sigma$, so one often writes it as $\Wg(\pi^{-1}\sigma)$.

By Schur-Weyl duality, the Haar twirl $\Phi_H^{(k)}$ has the expansion
\begin{equation}\label{eq:prelim-haar-twirl}
\Phi_H^{(k)}(X)=\sum_{\pi,\sigma\in S_k}T_\pi\Wg(\pi,\sigma)\Tr\left(T_\sigma^\dagger X\right).
\end{equation}
In this work, we denote $\cket{T}$ to represent $T$ and $\cbra{T}$ to represent $T^{\dagger}$. In this notation, the inner product $\Tr\left(T_\sigma^\dagger X\right)$ can be written as $\cbraket{T_{\sigma}}{X}$. Thus, we have
\begin{equation}\label{eq:prelim-haar-twirl_braket_notation}
\Phi_H^{(k)}(X)=\sum_{\pi,\sigma\in S_k} \Wg(\pi,\sigma) \cketbra{T_{\pi}}{T_{\sigma}}\cket{X}.
\end{equation}
The Haar twirl $\Phi_H^{(k)}$ is represented as
\begin{equation}\label{eq:haar-twirl_braket_notation}
\Phi_H^{(k)} =\sum_{\pi,\sigma\in S_k} \Wg(\pi,\sigma) \cketbra{T_{\pi}}{T_{\sigma}}.
\end{equation}

When moving to the Clifford twirl, we need to consider the space of operators commuting with $C^{\otimes k}$ for every $C\in\mathrm{Cl}_n$. This is the $k$-copy Clifford commutant, which contains and is larger than the space formed by the permutation operators. Following Gross, Nezami, and Walter~\cite{Gross2021Clifford}, a basis of the Clifford commutant can be labeled by binary subspaces of $\mathbb F_2^{2k}$ called stochastic Lagrangian subspaces. For two vectors $z=(u,v)$ and $z'=(u',v')$ in $\mathbb{F}_2^{2k} = \mathbb{F}_2^k\oplus\mathbb{F}_2^k$, we define their signed weight, the binary dot product, and the coordinatewise product as follows.
\begin{equation}
\label{eq:binary-ops}
\wt(z)=|u|-|v|,\quad z\cdot z'=u\cdot u'+v\cdot v'\pmod 2,\quad zz'=(uu',vv').
\end{equation}
One can verify that $\wt(z)\equiv z\cdot z\pmod 2$. Then, for any two vectors $x, y\in \F_2^{2k}$, we have the following identity
\begin{align}
\label{eq:weight-sum}&\wt(x+y)=\wt(x)+\wt(y)-2\wt(xy);\\
\label{eq:weight-product}&\wt(xy)\equiv x\cdot y\pmod 2.
\end{align}
We now present the definition of the stochastic Lagrangian subspace below.

\begin{definition}[Stochastic Lagrangian subspace]\label{def:lagrangian}
A linear subspace $T\subseteq \F_2^{2k}$ is a stochastic Lagrangian subspace iff
\begin{enumerate}
\item $\forall z = (u, v)\in T, \wt(z) = u\cdot u-v\cdot v = 0\bmod 4$.
\item $\dim T = k$.
\item $(\mathbf 1,\mathbf 1)=\mathbf 1_{2k}\in T$.
\end{enumerate}
\end{definition}

Every stochastic Lagrangian subspace $T$ is automatically self-dual with respect to the dot product, $T=T^\perp$~\cite{Gross2021Clifford}, where the dual of a subspace $T$ is
\begin{equation}\label{eq:dual}
T^\perp=\{x\in\mathbb F_2^{2k}:x\cdot y=0, \forall y\in T\}.
\end{equation}
Indeed, if $x,y\in T$ then $x+y\in T$. By Definition~\ref{def:lagrangian}, $\wt(x)$, $\wt(y)$ ,$\wt(x+y)$ all equal $0$ modulo $4$. Hence $2\wt(xy)\equiv 0\pmod 4$, or equivalently, $\wt(xy) \equiv 0\pmod 2$ and $x\cdot y=0$. This implies $T\subseteq T^\perp$. Meanwhile, $\dim T^\perp=2k-\dim T=k=\dim T$, so $T=T^\perp$.

The $n$-qubit Clifford commutant is generated by a set $\Sigma_{k,k}$ of stochastic Lagrangian subspaces of $\F_2^{2k}$ (which we will refer to as Clifford commutant elements, in a slight abuse of language). Suppose $n\geq k-1$, then
\begin{equation}
\mathrm{Com}(\Cl_n^{\otimes k}) = \{X, XC^{\otimes k} = C^{\otimes k}X, \forall C\in \Cl_n\} = \Span\{R(T): T\in \Sigma_{k,k}\},
\end{equation}
where the bases below are linearly independent:
\begin{equation}
R(T) = r(T)^{\otimes n},\quad r(T) = \sum_{(u, v)\in T}\ketbra{u}{v}.
\end{equation}
Note that $r(T)$ is a $0$-$1$ matrix in the computational basis, so $R(T)$ is the $0$-$1$ indicator matrix of the tuples in $T^n$:
\begin{equation}
R(T) = \sum_{((u_1, v_1), \dots, (u_n, v_n))\in T^n} \bigotimes_{j=1}^n\ketbra{u_j}{v_j}.
\end{equation}
More generally, any computational-basis matrix entry of an $nk$-qubit operator $M$ is indexed by an $n$-tuple $Z = (z_1, \dots, z_n) \in (\F_2^{2k})^n$ with $z_j = (u_j, v_j) \in \F_2^k \oplus \F_2^k$, and we denote it by
\begin{equation}\label{eq:matrix-entry-Z}
M[Z] := \left(\bigotimes_{j=1}^n \bra{u_j}\right) M \left(\bigotimes_{j=1}^n \ket{v_j}\right) = \bra{x_1,\dots,x_k} M \ket{y_1,\dots,y_k},
\end{equation}
where, upon grouping the $nk$ qubits by copies rather than by qubit indices, $x_\alpha, y_\alpha \in \F_2^n$ are the $\alpha$-th copy bitstrings with $(x_\alpha)_j = (u_j)_\alpha$ and $(y_\alpha)_j = (v_j)_\alpha$. Writing $V(Z) = \Span(z_1, \dots, z_n) \subseteq \F_2^{2k}$ for the row span of $Z$, the matrix element of $R(T)$ satisfies
\begin{equation}\label{eq:R-indicator}
R(T)[Z] = \prod_{j=1}^{n}\mathbf{1}\{z_j\in T\} = \mathbf{1}\bigl\{V(Z) \subseteq T\bigr\}.
\end{equation}
Thus, $R(T)[Z]$ is nonzero only if $V(Z)\subseteq T$, in which case $\dim V(Z)\leq \dim T = k$.

One can see that permutations $S_k$ are a subset of $\Sigma_{k,k}$. For any permutation $\pi$, one can define
\begin{equation}
T_{\pi} = \{(x, \pi x), x\in \F_2^k\},
\end{equation}
which is a valid stochastic Lagrangian subspace. The identity element is $T_e=\{(u,u):u\in\F_2^k\}$. In the following, we will use $T$ to also represent $R(T)$ and $r(T)$ for simplicity. Meanwhile, when writing a Clifford commutant element $T\in S_k$, we mean that there exists a permutation $\pi\in S_k$, such that $T = T_{\pi}$. In this sense, $S_k\subseteq \Sigma_{k,k}$. We use $\Sigma_{k,k}\setminus S_k$ to represent all non-permutation Clifford commutant elements.

Similar to the Haar case, the Clifford Gram matrix is defined as
\begin{equation}\label{eq:prelim-clifford-gram}
G_C(T,T'):= \Tr\left(R(T)^\dagger R(T')\right)=d^{\dim(T\cap T')}.
\end{equation}
One can notice that the permutation block of $G_C$ agrees with $G_H$. The Clifford Weingarten matrix is the inverse Clifford Gram matrix:
\begin{equation}
\Wg_C(T,T'):=\left(G_C^{-1}\right)(T,T').
\end{equation}

Correspondingly, by Clifford Schur-Weyl duality, the Clifford twirl $\Phi_C^{(k)}$ has the expansion
\begin{equation}\label{eq:prelim-clif-twirl}
\Phi_C^{(k)} =\sum_{T,T'\in \Sigma_{k,k}} \Wg_C(T,T') \cketbra{T}{T'},
\end{equation}
where $\cket{T}$ represents $R(T)$, and $\cbraket{T}{X} = \Tr\left( R(T)^{\dagger} X\right)$. In particular, for a map of the form $\cketbra{T_1}{T_2}$, we have
\begin{align}
&[\cketbra{T_1}{T_2}\otimes \id] (P^{EPR}) = d^{-k} \cket{T_1}\otimes \cket{T_2},\\
&\Vert [\cketbra{T_1}{T_2}\otimes \id] (P^{EPR})\Vert_{\infty}
 = d^{-k}\Vert R(T_1)\otimes R(T_2)\Vert_{\infty} = d^{-k} \Vert R(T_1)\Vert_{\infty}\Vert R(T_2)\Vert_{\infty}.
\end{align}
Using the Clifford twirl expansion in Eq.~\eqref{eq:prelim-clif-twirl} together with Clifford and Haar Weingarten bounds, Ref.~\cite{liu2026almostquadruplyoptimalunitary} bounded the Choi-state norm in Eq.~\eqref{eq:epr_norm} for a Clifford $k$-design flanked by parallel local unitary layers in terms of local operator norms over non-permutation commutant elements.
\begin{lemma}[Local-to-global norm reduction~{\cite[Eqs.~(60)--(71)]{liu2026almostquadruplyoptimalunitary}}]
\label{lem:local-to-global}
Suppose that $k\geq 4$ and $\xi\geq 28k$. Partition a $\xi$-qubit system into $m$ disjoint subsystems $I_1, \dots, I_m$ of sizes $\ell_1, \dots, \ell_m$ with $\sum_{i=1}^m \ell_i = \xi$. Consider the ensemble $\mathcal{E}$ of unitaries of the form
\begin{equation}
U = \left(\bigotimes_{i=1}^m V_{i,2}\right) C \left(\bigotimes_{i=1}^m V_{i,1}^\dagger\right),
\end{equation}
where $C$ is sampled from an exact $\xi$-qubit Clifford $k$-design, and for each $i \in \{1,\dots,m\}$, $V_{i,1}$ and $V_{i,2}$ are sampled independently from a unitary ensemble $\mathcal{E}_i$ on $I_i$. Then,
\begin{equation}\label{eq:global-reduction}
\frac{2^{2\xi k}}{k!}\left(1+\frac{k^2}{2^{\xi+1}}\right) \left\|[(\Phi_{\mathcal{E}}^{(k)}-\Phi_H^{(k)})\otimes \id](P^{EPR})\right\|_\infty \le 2^{k-\xi+3} + \frac{6}{k!}\sum_{T\in\Sigma_{k,k}\setminus S_k} \prod_{i=1}^m f_i(T)^2,
\end{equation}
where $f_i(T) = \Vert\Phi_{\mathcal{E}_i}^{(k)}(R(T))\Vert_\infty$ is evaluated on the $\ell_i$-qubit subsystem $I_i$.
\end{lemma}

Each Clifford commutant element carries two defect subspaces~\cite[Proposition~4.17]{Gross2021Clifford},
\begin{equation}
\label{eq:defects}
N_L(T)=\{u\in\mathbb F_2^k:(u,0)\in T\},\quad N_R(T)=\{v\in\mathbb F_2^k:(0,v)\in T\},
\end{equation}
where we denote
\begin{equation}
m_T = \dim N_L(T) = \dim N_R(T)
\end{equation}
to represent their dimension. We also call it the defect dimension of $T$ for simplicity. It was proved that~\cite[Proposition~4.17 and Lemma~4.23]{Gross2021Clifford}:
\begin{equation}\label{eq:defectnorm}
\Vert R(T)\Vert_{\infty} = d^{m_T}.
\end{equation}
Then for any Clifford commutant element $T$, we have the bound
\begin{equation}
1\leq \Vert T\Vert_{\infty}\leq d^{k},
\end{equation}
where for any permutation $\pi$,
\begin{equation}
\Vert T_{\pi}\Vert_{\infty} = 1.
\end{equation}

Meanwhile, for $T,T'\in\Sigma_{k,k}$, we define their distance to be
\begin{equation}
\delta(T,T') := k-\dim(T\cap T').
\end{equation}
For permutation subspaces $T_\pi,T_\sigma\in S_k$, this distance agrees with the transposition length:
\begin{equation}
\delta(T_\pi,T_\sigma) = k-c(\pi^{-1}\sigma).
\end{equation}
We denote $\delta(T) = \delta(T, T_e)$ for simplicity, where $e$ is the identity. The number of permutations with $\delta(T_\pi)=m$ is the unsigned Stirling number
\begin{equation}
\#\{\pi\in S_k:\delta(T_\pi)=m\}
=
\begin{bmatrix}
k\\ k-m
\end{bmatrix},
\end{equation}
which satisfies
\begin{equation}
\sum_{m=0}^{k-1} \begin{bmatrix}
k\\ k-m
\end{bmatrix} x^m = \prod_{j=0}^{k-1}(1+jx).
\end{equation}
One can verify that
\begin{equation}
|S_k| = \sum_{m=0}^{k-1} \begin{bmatrix}
k\\ k-m
\end{bmatrix} = k!.
\end{equation}

Similarly, for the Clifford commutant, the number of commutant elements with $\delta(T)=m$ is given by the Gaussian binomial coefficient over $\mathbb{F}_2$,
\begin{equation}
\#\{T\in \Sigma_{k,k}:\delta(T)=m\} = 2^{m(m-1)/2}\binom{k-1}{m}_{2},
\end{equation}
which satisfies
\begin{equation}\label{eq:clifweingartensum}
\sum_{m=0}^{k-1} 2^{m(m-1)/2}
\binom{k-1}{m}_{2} x^m = \prod_{j=0}^{k-2}(1+2^jx).
\end{equation}
Correspondingly, the size of $\Sigma_{k,k}$ is given by
\begin{equation}
|\Sigma_{k,k}| = \prod_{j=0}^{k-2}(1+2^j) = 2^{\cO(k^2)}.
\end{equation}

We also define two Clifford commutant elements $(T, T')$ to be equivalent if there exists a permutation $\pi\in S_k$ such that $T = T'T_\pi$. We write $[T]\in \Sigma_{k,k}/S_k$ to represent this equivalence class, and we define
\begin{equation}\label{eq:delta-rep}
\delta(\overline T)=\min_{\pi\in S_k}\delta(T,T_\pi),
\end{equation}
to denote the distance of $T$ to the permutation group. It can be verified that $\min_{\pi}\delta(T,T_\pi)$ is a class invariant, so the above definition is legitimate. For a non-permutation commutant element $T\notin S_k$, we have $\delta(\overline T)\ge 1$, because $\delta(T,T_\pi)=0$ would give $T=T_\pi$.

\section{Main results}\label{sec:main-results}
In this section, we present our optimal-magic circuit construction for design generation, explain the intuition, develop the matching upper and lower bounds on the $T$-gate count, and present the resulting one-dimensional quadruply optimal design.

\subsection{Circuit construction and the diagonal phase sampler}\label{sec:circuit-construction}
We first consider realizing the design with optimal magic gate count on a 1D $\xi$-qubit system. Later we use the gluing lemma~\cite{Schuster2025Gluing} to further make the depth also optimal. We partition the $\xi$ qubits into $m$ contiguous intervals $I_1, \dots, I_m$ of lengths $\ell_i \in [Lk, 2Lk]$ such that $\sum_{i=1}^m \ell_i = \xi$, where $L > 0$ is a sufficiently large constant. When $\ell \mid \xi$, we simply take all intervals to have the same length $\ell_i = \ell$.

\begin{figure}[!htpb]
\centering
\resizebox{0.7\textwidth}{!}{%
\begin{tikzpicture}[
  x=1cm,y=1cm,font=\small,
  line/.style={draw=black!75,line width=.65pt},
  local/.style={draw=black!75,fill=white,minimum width=1.26cm,
                 minimum height=.52cm,inner sep=2pt},
  magic/.style={local,fill=blue!7},
  every node/.style={outer sep=0pt}]
  \node[anchor=west,font=\bfseries] at (0,0) {(a) Global circuit};
  \foreach \i/\y in {1/-.72,2/-1.30,m/-2.34}{
    \node[anchor=east] at (1.65,\y) {$I_{\i}$};
    \draw[line] (1.85,\y)--(10.75,\y);
    \node[local] at (3.18,\y) {$V_{\ell_{\i},1}^{\dagger}$};
    \node[local] at (9.38,\y) {$V_{\ell_{\i},2}$};
  }
  \node at (3.18,-1.82) {$\vdots$};
  \node at (9.38,-1.82) {$\vdots$};
  \node[draw=black!75,fill=black!6,minimum width=2.5cm,
        minimum height=2.15cm,align=center] at (6.28,-1.53)
        {$C$\\[-1pt]\footnotesize Clifford $k$-design};

  \node[anchor=west,font=\bfseries] at (0,-3.28) {(b) Local block $V_\ell$};
  \draw[line] (1.85,-4.02)--(10.75,-4.02);
  \node[magic] at (2.75,-4.02) {$D_1$};
  \node[local] at (4.35,-4.02) {$H^{\otimes\ell}$};
  \node[magic] at (5.95,-4.02) {$D_2$};
  \node[local] at (7.55,-4.02) {$H^{\otimes\ell}$};
  \node[local] at (9.15,-4.02) {$L_\ell$};
  \node[font=\footnotesize] at (2.75,-4.62) {$D_Z$};
  \draw[line] (3.63,-4.34)--(3.63,-4.48)--(8.27,-4.48)--(8.27,-4.34);
  \node[font=\footnotesize,anchor=north] at (5.95,-4.49) {$D_X$};
\end{tikzpicture}%
}
\caption{Conversion of a global Clifford $k$-design into an approximate unitary $k$-design. (a) A $\xi$-qubit magic-augmented circuit composed of a global Clifford gate $C$ from a Clifford $k$-design flanked by local blocks. The system is partitioned into intervals $I_i$ of length $\ell_i=\Theta(k)$ where $\sum_i \ell_i = \xi$. (b) The structure of the local block. Each local block is composed of two diagonal unitary layers $D_1$ and $D_2$, where $D_2$ is transformed to the $X$ basis through a layer of Hadamard gates $H^{\otimes \ell}$, followed by a random Clifford gate $L_\ell$.}
\label{fig:conversion-circuit}
\end{figure}
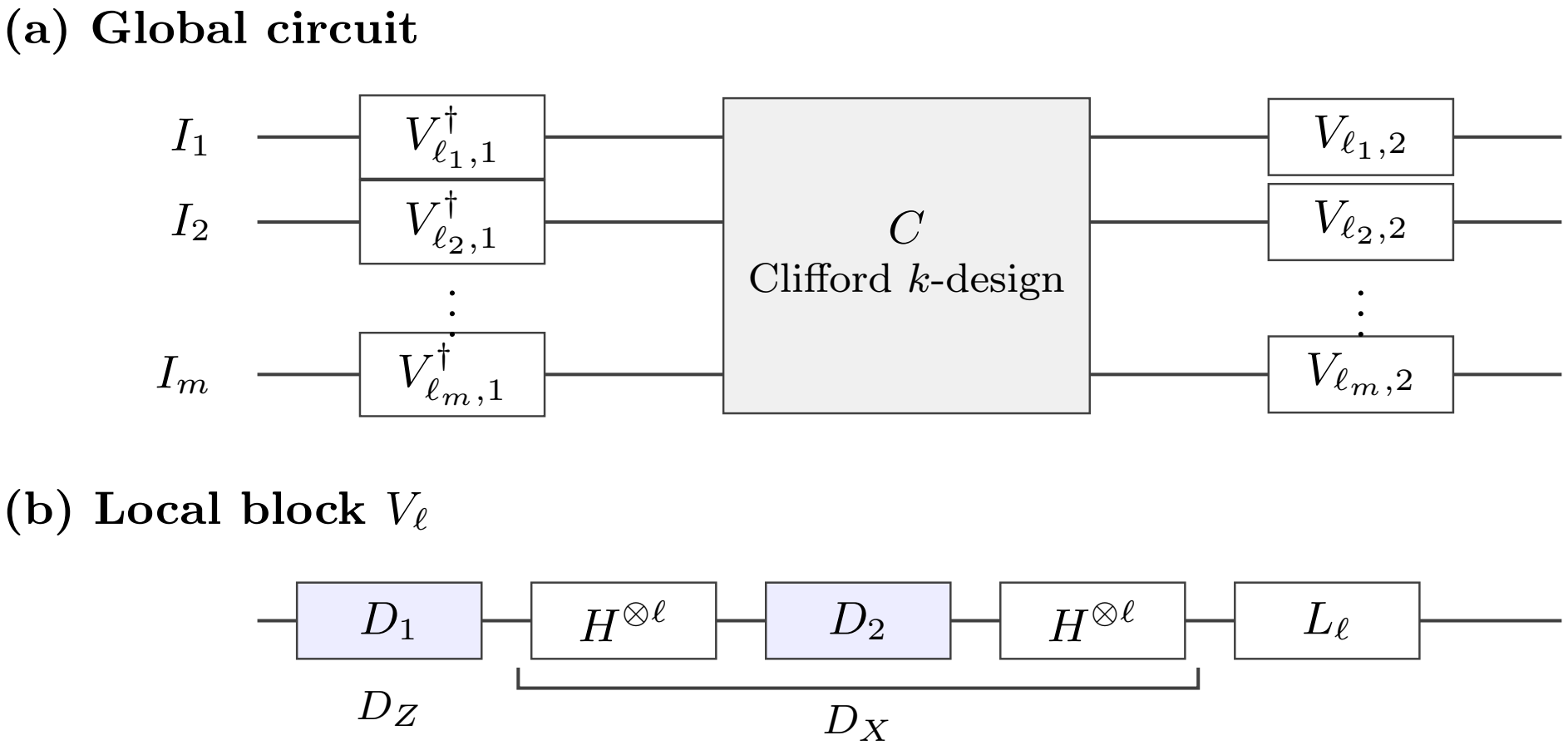

Our global circuit follows the magic-augmented architecture of Refs.~\cite{Zhang2026magic,liu2026almostquadruplyoptimalunitary}. It is composed of a random $\xi$-qubit Clifford gate $C$ from a Clifford $k$-design flanked with independent local non-Clifford blocks $V_{i,1}, V_{i,2}$ acting on each interval $I_i$, the global unitary is
\begin{equation}\label{eq:global-circuit}
U = \left(\bigotimes_{i=1}^m V_{i,2}\right) C \left(\bigotimes_{i=1}^m V_{i,1}^\dagger\right),
\end{equation}
as shown in Fig.~\ref{fig:conversion-circuit}(a). We denote the ensemble of $U$ by $\mathcal{E}_u$ and the ensemble of a single $\ell$-qubit local block $V_\ell$ by $\mathcal{E}_{v,\ell}$. Because the three layers in Eq.~\eqref{eq:global-circuit} are sampled independently, the $k$-fold twirling channel of $\mathcal{E}_u$ factorizes as
\begin{equation}\label{eq:global-twirl}
\Phi_{\mathcal{E}_u}^{(k)} = A\,\Phi_C^{(k)}\,A^\dagger, \quad A = \bigotimes_{i=1}^m \Phi_{\mathcal{E}_{v,\ell_i}}^{(k)}.
\end{equation}
Here $A^\dagger$ and $A$ are the twirling channels of $\bigotimes_{i=1}^m V_{i,1}^\dagger$ and $\bigotimes_{i=1}^m V_{i,2}$, respectively. Both $A$ and $A^\dagger$ are completely positive maps.

The architecture of the local block $V_{\ell}$ is the key point in achieving the optimal magic, which is our main technical contribution in this work. We construct $V_\ell$ from a computational-basis diagonal unitary ensemble $\mathcal{D}_\ell$, where $\forall D \in \mathcal{D}_\ell$, $D\ket{x} = \omega(x)\ket{x}$ with $|\omega(x)| = 1$. Specifically, we sample two independent diagonal unitaries $D_1, D_2 \sim \mathcal{D}_\ell$ and an independent uniformly random $\ell$-qubit Clifford $L_\ell \sim \Cl_\ell$, and define the local block as
\begin{equation}\label{eq:local-block}
V_\ell = L_\ell D_X D_Z, \quad D_Z = D_1, \quad D_X = H^{\otimes\ell} D_2 H^{\otimes\ell},
\end{equation}
as illustrated in Fig.~\ref{fig:conversion-circuit}(b). Here, $H$ is the Hadamard gate transforming a $Z$-diagonal unitary to an $X$-diagonal unitary. Since $L_\ell H^{\otimes\ell}$ has the same distribution as $L_\ell$, $V_\ell$ is distributed identically to $L_\ell D_2 H^{\otimes\ell} D_1$. Writing $\Phi_D^{(k)}$ for the $k$-fold twirling channel of $\mathcal{D}_\ell$ and $\mathcal{H}_\ell(X) = H^{\otimes\ell k} X H^{\otimes\ell k}$ for conjugation by the transversal Hadamard, the $k$-fold twirling channel of the local block is
\begin{equation}\label{eq:local-channel}
\Phi_{\mathcal{E}_{v,\ell}}^{(k)} = \Phi_C^{(k)} \circ \Phi_D^{(k)} \circ \mathcal{H}_\ell \circ \Phi_D^{(k)}.
\end{equation}

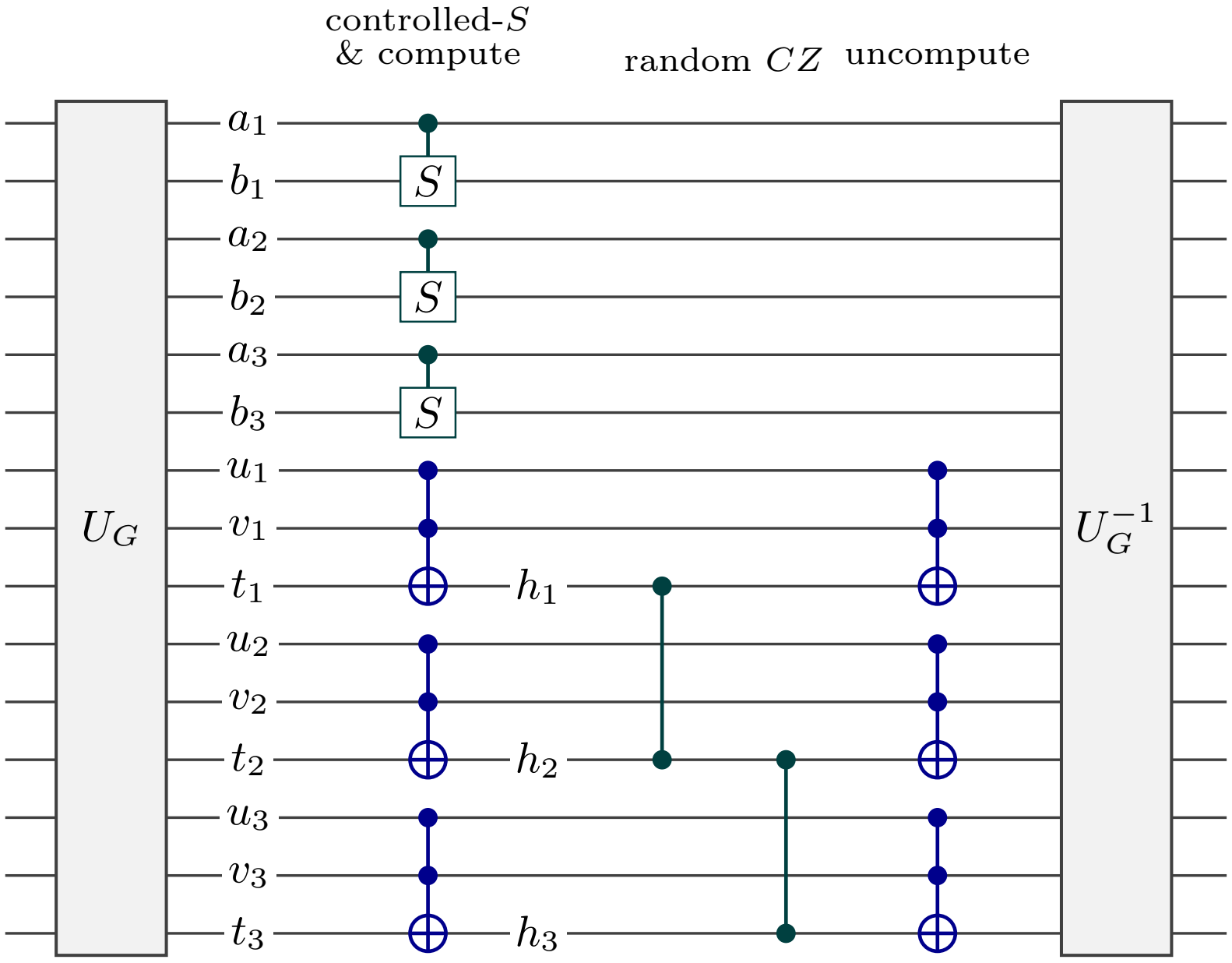
\begin{figure}[t]
\centering
\resizebox{0.58\textwidth}{!}{%
\begin{tikzpicture}[
  x=1cm,y=.42cm,font=\small,
  wire/.style={draw=black!75,line width=.55pt},
  phase/.style={draw=teal!50!black,line width=.75pt},
  compute/.style={draw=blue!55!black,line width=.75pt},
  basis/.style={draw=black!75,fill=black!5,line width=.65pt},
  every node/.style={outer sep=0pt}]
  \foreach \y in {0,-1,...,-14}
    \draw[wire] (.08,\y)--(8.95,\y);
  \draw[basis] (.45,.38) rectangle (1.25,-14.38);
  \draw[basis] (7.75,.38) rectangle (8.55,-14.38);
  \node at (.85,-7) {$U_G$};
  \node at (8.15,-7) {$U_G^{-1}$};
  \foreach \y/\lbl in {0/a_1,-1/b_1,-2/a_2,-3/b_2,-4/a_3,-5/b_3,
    -6/u_1,-7/v_1,-8/t_1,-9/u_2,-10/v_2,-11/t_2,-12/u_3,-13/v_3,-14/t_3}
    \node[fill=white,inner xsep=1.3pt] at (1.85,\y) {$\lbl$};

  \foreach \y in {0,-2,-4}{
    \draw[phase] (3.15,\y)--(3.15,\y-1);
    \fill[teal!50!black] (3.15,\y) circle (2pt);
    \node[draw=teal!50!black,fill=white,minimum width=4mm,
          minimum height=3.6mm,inner sep=0pt] at (3.15,\y-1) {$S$};
  }
  \foreach \x in {3.15,6.85}{
    \foreach \y in {-6,-9,-12}{
      \draw[compute] (\x,\y)--(\x,\y-2);
      \fill[blue!55!black] (\x,\y) circle (2pt);
      \fill[blue!55!black] (\x,\y-1) circle (2pt);
      \draw[compute,fill=white] (\x,\y-2) circle (3.7pt);
      \draw[compute] ([xshift=-3.6pt]\x,\y-2)--([xshift=3.6pt]\x,\y-2);
      \draw[compute] ([yshift=-3.6pt]\x,\y-2)--([yshift=3.6pt]\x,\y-2);
    }
  }
  \foreach \y/\idx in {-8/1,-11/2,-14/3}
    \node[fill=white,inner xsep=1.1pt] at (3.95,\y) {$h_{\idx}$};
  \foreach \x/\ytop/\ybottom in {4.85/-8/-11,5.75/-11/-14}{
    \draw[phase] (\x,\ytop)--(\x,\ybottom);
    \fill[teal!50!black] (\x,\ytop) circle (2pt);
    \fill[teal!50!black] (\x,\ybottom) circle (2pt);
  }
  \node[font=\scriptsize,anchor=south,align=center] at (3.15,.65) {controlled-$S$\\[-1pt]\& compute};
  \node[font=\scriptsize,anchor=south] at (5.30,.65) {random $CZ$};
  \node[font=\scriptsize,anchor=south] at (6.85,.65) {uncompute};
\end{tikzpicture}%
}
\caption{One round $D_{\mathrm{round}}$ of the diagonal phase sampler, illustrated for $\ell=15$ qubits. First implement a uniformly random linear basis change $U_G\ket{x} = \ket{Gx}$ with $G\in\mathrm{GL}(\ell,\F_2)$. Then each controlled-$S$ gate makes the phase accumulate $i^{a_i b_i}$, and each Toffoli gate computes $h_i=t_i\oplus u_i v_i$. The random $CZ$ gates associated with random graph $\Gamma\sim G(r,1/2)$ (shown with edges $\{1,2\}$ and $\{2,3\}$) makes the phase accumulate $(-1)^{\sum_{\{i,j\}\in E(\Gamma)} h_i h_j}$. After that the Toffolis and $U_G^{-1}$ recover all computational-basis bits.}
\label{fig:phase-round}
\end{figure}

We now specify the diagonal phase sampler $\mathcal{D}_\ell$. Each unitary gate $D \sim \mathcal{D}_\ell$ is the product of $R_{\mathrm{rnd}} = \cO(1)$ rounds of independent random diagonal unitary $D_{\mathrm{round}}$. Set $r = \lfloor \ell/5 \rfloor$. Each round $D_{\mathrm{round}}$ acts on $\ell$ qubits in four steps, illustrated in Fig.~\ref{fig:phase-round}.
\begin{enumerate}
\item \emph{Random linear basis change.} Sample an invertible binary matrix $G \in \mathrm{GL}(\ell,\F_2)$ uniformly at random and apply the reversible CNOT circuit $U_G$ such that $U_G\ket{x} = \ket{Gx}$. Partition the first $2r$ qubits into $r$ disjoint pairs $(a_i, b_i)$ and the next $3r$ qubits into $r$ disjoint triples $(u_i, v_i, t_i)$, leaving the remaining $\ell - 5r$ qubits idle.
\item \emph{Parallel controlled-$S$ and Toffoli layer.} Apply a controlled-$S$ gate to each pair $(a_i, b_i)$, accumulating phase $i^{a_i b_i}$. In parallel, apply a Toffoli gate to each triple $(u_i, v_i, t_i)$, updating the value of the target qubit to $h_i = t_i \oplus u_i v_i$.
\item \emph{Random $CZ$ gate.} Sample a random graph $\Gamma\sim G(r, 1/2)$ on $\{1,\dots,r\}$ by including each pair $\{i,j\}$ ($1 \le i < j \le r$) as the graph edge with probability $1/2$. Apply a $CZ$ gate to $(h_i, h_j)$ for every edge $\{i,j\} \in E(\Gamma)$.
\item \emph{Uncomputation.} Finally, undo all Toffoli gates and apply $U_G^{-1}$ to restore the computational-basis state $\ket{x}$.
\end{enumerate}
Because all basis changes and Toffoli gates are uncomputed at the end of the round, $D_{\mathrm{round}}$ is diagonal in the computational basis, and
\begin{equation}\label{eq:round-phase}
D_{\mathrm{round}}\ket{x} = i^{\sum_{i=1}^r a_i b_i} (-1)^{\sum_{\{i,j\}\in E(\Gamma)} h_i h_j}\ket{x},
\end{equation}
where all bits $a_i, b_i, h_i$ are evaluated on the bitstring $Gx$.

Here, we explain the intuition behind the local block $V_{\ell}$ architecture. Previous work has shown that alternating random $Z$- and $X$-diagonal unitaries can generate approximate unitary designs~\cite{Nakata2017Diagonal}, which motivates using diagonal unitaries in two bases to suppress every non-permutation Clifford commutant element $R(T)$. For a computational-basis diagonal unitary $D\ket{x} = \omega(x)\ket{x}$, the $k$-fold twirl acts on each basis matrix element as
\begin{equation}
\Phi_D^{(k)}\bigl(\ketbra{x_1,\dots,x_k}{y_1,\dots,y_k}\bigr) = \mathbb{E}_{D}\!\left[\prod_{\alpha=1}^k \omega(x_\alpha)\omega(y_\alpha)^{-1}\right]\ketbra{x_1,\dots,x_k}{y_1,\dots,y_k},
\end{equation}
where $x_\alpha, y_\alpha \in \F_2^\ell$. Thus $\Phi_D^{(k)}$ rescales every nonzero entry of $R(T)$ by an average phase. Recall from Eq.~\eqref{eq:R-indicator} that each nonzero entry of $R(T)$ is labeled by vectors $(z_1,\dots,z_\ell) \in T^\ell$ across the $\ell$ qubits, which span a subspace $V = \Span(z_1,\dots,z_\ell) \subseteq T$. Applying the random invertible linear map $G \in \mathrm{GL}(\ell,\F_2)$ across all $k$ copies replaces $(z_1,\dots,z_\ell)$ with random invertible linear combinations that span the same subspace $V$. Consequently, the average phase depends only on the subspace $V$, and all gates inside a round act on randomized vectors from $V$. The goal is therefore to design the diagonal phase sampler so that the average phase is strongly suppressed for every large subspace $V \subseteq T$.

To suppress a given subspace $V \subseteq T$, a natural first attempt is to use single-qubit $T$ gates, which act on each vector $z=(u,v)\in V$ with phase $e^{i\pi(|u|-|v|)/4} = (-1)^{\wt(z)/4}$. However, because $\Vert R(T)\Vert_{\infty} = d_\ell^{m_T}$ grows exponentially with $m_T$, suppressing $R(T)$ in $\cO(1)$ rounds requires the single-round suppression to strengthen as $m_T$ increases. Single-qubit $T$ gates fail this requirement because $\wt(z)$ can be divisible by $8$ for a large portion of the vectors in $V$ regardless of how large $m_T$ is, preventing the average phase from decaying rapidly with $m_T$. By contrast, a controlled-$S$ gate on qubits $(a,b)$ brings the quadratic phase $i^{ab}$, giving the $k$-copy phase $i^{\wt(z_a z_b)} = (-1)^{\wt(z_a z_b)/2}$ on pairs of vectors $z_a, z_b \in V$. Even when many individual vectors have $\wt(z)=0$, their coordinatewise products $z_a z_b$ can still have $\wt(z_a z_b)\equiv 2\pmod 4$ and contribute to reducing the average phase. At larger $k$, however, controlled-$S$ gates alone can still fail if a large subspace $V \subseteq T$ satisfies $\wt(z_a z_b)\equiv 0\pmod 4$ for all $z_a, z_b \in V$. To close this loophole, the parallel Toffoli gates compute $h_i = z_{t_i} + z_{u_i} z_{v_i}$ and the random $CZ$ gates bring the $k$-copy phase $(-1)^{h_i \cdot h_j}$, which averages to zero whenever $h_i \cdot h_j = 1$. For the average phase to remain large, both the controlled-$S$ phases and the random $CZ$ phases must exhibit limited cancellation. As we show in Appendix~\ref{sec:diag-proof}, these requirements impose strong restrictions on the dimension of the underlying subspace $V$, allowing the two types of gates to jointly suppress non-permutation Clifford commutant elements with only $\cO(\ell)$ $T$ gates.

Finally, the Hadamard layer, the second diagonal layer, and the random Clifford gate $L_\ell$ turn this phase suppression into operator-norm decay. Write $R_T^D = (\Phi_D^{(k)} \circ \mathcal{H}_\ell \circ \Phi_D^{(k)})(R(T))$. After the first diagonal layer suppresses entries spanning large subspaces of $T$, the Hadamard layer $\mathcal{H}_\ell$ spreads the surviving low-dimensional entries across the basis so that individual entries become exponentially small, and the second diagonal layer further suppresses the high-dimensional entries generated by $\mathcal{H}_\ell$. Even so, many exponentially small entries in $R_T^D$ can still add up coherently and keep the operator norm $\Vert R_T^D \Vert_\infty$ large. Applying the random Clifford $L_\ell$ at the end of $V_\ell$ breaks this coherent addition and suppresses $\Vert \Phi_{\mathcal{E}_{v,\ell}}^{(k)}(R(T)) \Vert_\infty$.

We now count the resources of the local blocks on a one-dimensional nearest-neighbor line without ancillas. The CNOT circuits $U_G$ and $U_G^{-1}$, the random $CZ$ gate layer on $r = \lfloor \ell/5 \rfloor$ qubits, the Hadamard gate layer, and the local Clifford $L_\ell$ are all $\ell$-qubit Clifford gates. They are all implementable in $\cO(\ell)$ depth with $\cO(\ell^2)$ 2-qubit elementary Clifford gates in a 1D system~\cite{Bravyi2021Hadamard}. All non-Clifford gates come from the $r$ controlled-$S$ gates and $2r$ Toffoli gates per round, each requiring a constant number of $T$ gates. Since $R_{\mathrm{rnd}} = \cO(1)$, the non-Clifford part costs $\cO(\ell)$ $T$ gates in total with $\cO(1)$ depth and $\cO(\ell)$ elementary gates.

In summary, each block $V_{\ell}$ requires $\cO(\ell)$ $T$ gates, $\cO(\ell^2)$ elementary gates, $\cO(\ell)$ 1D depth, and no ancillas. Running the $m$ intervals of lengths $\ell_i = \Theta(k)$ ($\sum_{i=1}^m \ell_i = \xi$) in parallel therefore adds $\sum_{i=1}^m \cO(\ell_i) = \cO(\xi)$ $T$ gates, $\sum_{i=1}^m \cO(\ell_i^2) = \cO(\xi k)$ elementary gates, $\cO(k)$ 1D nearest-neighbor depth, and zero ancillas.

\subsection{From Clifford $k$-designs to unitary $k$-designs}\label{sec:conversion}
We now show that the magic-augmented circuit defined above forms a relative-error approximate unitary $k$-design as long as the local block size $\ell_i = \Theta(k)$. This establishes the result that $\cO(\xi)$ $T$ gates suffice to turn a Clifford $k$-design into a unitary $k$-design. The result is summarized below.

\begin{theorem}[Clifford-to-unitary $k$-design with linear $T$-count]\label{thm:conversion}
There exist constants $C_0, L > 0$ such that, for all $k \ge 4$ and $\xi \ge C_0 k$, the magic-augmented ensemble $\mathcal{E}_u$ in Eq.~\eqref{eq:global-circuit} with local blocks $\mathcal{E}_{v,\ell_i}$ of lengths $\ell_i \in [Lk, 2Lk]$ is a relative-error approximate unitary $k$-design with error at most $2^{k-\xi+4}$. Beyond the Clifford $k$-design $C$, the circuit uses $\cO(\xi)$ $T$ gates, $\cO(\xi k)$ one- and two-qubit gates, $\cO(k)$ additional 1D nearest-neighbor depth, and no ancillas.
\end{theorem}

If the central Clifford $C$ is itself an $\eta$-relative-error approximate Clifford $k$-design rather than exact, flanking it with the completely positive maps $A$ and $A^\dagger$ in Eq.~\eqref{eq:global-twirl} preserves the completely positive order and increases the relative error to at most $(1+\eta)(1 + 2^{k-\xi+4}) - 1$.

To prove Theorem~\ref{thm:conversion}, we apply the relative-error criterion in Eq.~\eqref{eq:epr_norm} with the local-to-global norm reduction in Lemma~\ref{lem:local-to-global}. The error is bounded by $2^{k-\xi+3} + \frac{6}{k!}\sum_{T\in\Sigma_{k,k}\setminus S_k} \prod_{i=1}^m f_i(T)^2$ where
\begin{equation}
f_\ell(T) = \left\|\Phi_{\mathcal{E}_{v,\ell}}^{(k)}(R(T))\right\|_\infty.
\end{equation}
The term $2^{k-\xi+3}$ is already within the target error, and the remaining goal is to show $f_\ell(T)$ is small enough. We present its bound in the following proposition. The proof combines the entrywise phase decay of the diagonal sampler, Fourier cancellation across the Hadamard layer, and Clifford averaging over orthogonal defect blocks. We provide the full details in Appendix~\ref{sec:local-proof}.

\begin{proposition}[Local block norm decay]\label{prop:local}
There exist constants $L, C > 0$ such that for every $\ell \ge Lk$ and every non-permutation commutant element $T \in \Sigma_{k,k} \setminus S_k$,
\begin{equation}\label{eq:local-norm}
f_\ell(T) = \left\|\Phi_{\mathcal{E}_{v,\ell}}^{(k)}(R(T))\right\|_\infty \le 2^{-(\ell - C k)\lambda(\delta(\overline{T}))},
\end{equation}
where $\lambda(\delta) := \max\left\{1, \frac{\delta}{7}\right\}$.
\end{proposition}

With Proposition~\ref{prop:local}, Theorem~\ref{thm:conversion} follows by summing the local bounds over $\Sigma_{k,k} \setminus S_k$.

\begin{proof}[Proof of Theorem~\ref{thm:conversion}]
The gate-count, depth, and ancilla bounds were established at the end of Section~\ref{sec:circuit-construction}. It remains to bound the relative error, which reduces to bounding
\begin{equation}\label{eq:thm1-error-sum}
\frac{1}{k!}\sum_{T\in\Sigma_{k,k}\setminus S_k} \prod_{i=1}^m f_{\ell_i}(T)^2.
\end{equation}
Note that $\xi\geq C_0k$. Choose $L \ge 8 C$ so that $\ell_i - C k \ge \frac{7}{8}\ell_i$ on every interval $I_i$, and take $C_0 \ge \max\{L, 28\}$. Recall that $d_\xi = 2^\xi$, and set $x = d_\xi^{-1/28}$. Using the inequality $\lambda(\delta) \ge \frac{6}{7} + \frac{\delta}{49}$ for all $\delta \ge 1$, Proposition~\ref{prop:local} yields
\begin{equation}
\prod_{i=1}^m f_{\ell_i}(T)^2 \le \prod_{i=1}^m 2^{-\frac{7}{4}\ell_i \lambda(\delta(\overline{T}))} = d_\xi^{-(7/4)\lambda(\delta(\overline{T}))} \le d_\xi^{-3/2}\, x^{\delta(\overline{T})}
\end{equation}
for every $T \in \Sigma_{k,k} \setminus S_k$.

Next, we group the non-permutation commutant element $T \in \Sigma_{k,k} \setminus S_k$ into right-permutation equivalence classes $[T] \in (\Sigma_{k,k} \setminus S_k)/S_k$. Each equivalence class has size at most $k!$. Combining the Clifford distance generating function in Eq.~\eqref{eq:clifweingartensum}, we obtain
\begin{equation}
\begin{aligned}
\frac{1}{k!}\sum_{T\in\Sigma_{k,k}\setminus S_k} \prod_{i=1}^m f_{\ell_i}(T)^2 &\le d_\xi^{-3/2} \sum_{[T]\in(\Sigma_{k,k}\setminus S_k)/S_k} x^{\delta(\overline{T})} \\
&\le d_\xi^{-3/2} \sum_{T\in \Sigma_{k,k}\setminus S_k} x^{\delta(T)}\\
&\le d_\xi^{-3/2} \left(\prod_{j=0}^{k-2}(1+2^j x) - 1\right) \\
&\le d_\xi^{-3/2}\, 2^k x.
\end{aligned}
\end{equation}
Here the last inequality uses $\prod_{j=0}^{k-2}(1+2^j x) \le e^u$ with $u := \sum_{j=0}^{k-2} 2^j x < 2^{k-1}x = 2^{k-1} 2^{-\xi/28} \le 1/2$ (recall that $\xi \ge 28k$), together with $e^u - 1 \le 2u$ for $0 \le u \le 1/2$.

Substituting this bound into Eq.~\eqref{eq:thm1-error-sum}, the relative error is at most
\begin{equation}
2^{k-\xi+3} + 6 \cdot 2^k d_\xi^{-3/2 - 1/28} \le 2^{k-\xi+4},
\end{equation}
since $6 d_\xi^{-3/2 - 1/28} \le 8 d_\xi^{-1} = 2^{-\xi+3}$. This completes the proof.
\end{proof}

\subsection{Optimal $T$-gate count and one-dimensional quadruply optimal designs}\label{sec:consequences}
Theorem~\ref{thm:conversion} turns a $\xi$-qubit Clifford $k$-design into a relative-error approximate unitary $k$-design using $\cO(\xi)$ $T$ gates. We now show that this linear $T$-gate count is necessary for any circuit implementing a relative-error $k$-design with $k \ge 4$, and then combine Theorem~\ref{thm:conversion} with the gluing lemma~\cite{Schuster2025Gluing} to obtain a one-dimensional quadruply optimal design.

\begin{proposition}[Linear lower bound on the $T$-gate count]\label{prop:magic-lower}
Let $\mathcal{E}$ be an $\varepsilon$-relative-error approximate unitary $k$-design on $n$ qubits with $k \ge 4$. Suppose each unitary $U \in \mathcal{E}$ is realized by an adaptive circuit using Clifford gates, $T$ gates, mid-circuit Pauli measurements with arbitrary classical feed-forward, and any number of ancillas initialized in stabilizer states. Let $t$ denote the number of $T$ gates in the circuit. Then the expected $T$-gate count over the ensemble and all measurement outcomes satisfies
\begin{equation}
\mathbb{E}[t] \ge n - \log\bigl(4(1+\varepsilon)\bigr).
\end{equation}
\end{proposition}

In particular, because the lower bound holds in expectation, any implementation of an $\varepsilon$-relative-error approximate unitary $k$-design with $k \ge 4$ must contain at least one circuit realization that uses at least $n - \log\bigl(4(1+\varepsilon)\bigr)$ $T$ gates.

\begin{proof}
Define $Q = \sum_{P \in \{I,X,Y,Z\}^{\otimes n}} P^{\otimes 4}$. One can verify that $Q/d^2$ ($d = 2^n$) is a projector and $Q \ge 0$. We use the inner product between the ensemble output state and $Q$ to prove the magic gate lower bound.

We first use the stabilizer nullity of the ensemble output state to lower bound the inner product. For any $N$-qubit pure state $\ket{\psi}$, its stabilizer nullity is $\nu(\ket{\psi}) = N - \log|\mathrm{Stab}(\ket{\psi})|$, where $\mathrm{Stab}(\ket{\psi})$ is the group of signed $N$-qubit Pauli operators satisfying $P\ket{\psi} = \ket{\psi}$~\cite{Beverland2020nonClifford}. Any pure stabilizer state has $0$ stabilizer nullity. As shown in Ref.~\cite{Beverland2020nonClifford}, $\nu$ is nonnegative, additive under tensor products, invariant under Clifford gates and adding stabilizer ancillas, and non-increasing under Pauli measurements. Moreover, each $T$ gate can be implemented using Clifford gates and a Pauli measurement by consuming one $\ket{T}$ magic state, which has $\nu(\ket{T}) = 1$.

For any $U \in \mathcal{E}$, consider its adaptive circuit realization on $\ket{0^n}$ together with its stabilizer ancillas. On each execution branch $s$ (specified by the measurement outcomes, with probability $p_s > 0$), the circuit applies $t_s$ $T$ gates and outputs a joint pure state $\ket{\Psi_s}$ on the system and ancillas. Mixing over $s$ and tracing out the ancillas produces $U\ket{0^n}$. Thus, we have
\begin{equation}
\sum_s p_s \Tr_{\mathrm{anc}}\!\left(\ketbra{\Psi_s}{\Psi_s}\right) = U\ketbra{0^n}{0^n}U^\dagger.
\end{equation}
Because $U\ketbra{0^n}{0^n}U^\dagger$ is pure, every branch with $p_s > 0$ must satisfy $\Tr_{\mathrm{anc}}(\ketbra{\Psi_s}{\Psi_s}) = U\ketbra{0^n}{0^n}U^\dagger$, so $\ket{\Psi_s} = U\ket{0^n} \otimes \ket{\phi_s}$ for some pure ancilla state $\ket{\phi_s}$. Since the stabilizer nullity $\nu$ starts at $0$ and increases by at most $1$ per $T$ gate, additivity and nonnegativity of $\nu$ give
\begin{equation}
\nu(U\ket{0^n}) \le \nu(U\ket{0^n}) + \nu(\ket{\phi_s}) = \nu(\ket{\Psi_s}) \le t_s,
\end{equation}
so $|\mathrm{Stab}(U\ket{0^n})| \ge 2^{n-t_s}$ for every branch $s$.

By definition, each element of $\mathrm{Stab}(U\ket{0^n})$ corresponds to a distinct Pauli string $P \in \{I,X,Y,Z\}^{\otimes n}$ with $\bra{0^n}U^\dagger P U\ket{0^n}^4 = 1$, while all other terms in $\Tr[Q(U\ketbra{0^n}{0^n}U^\dagger)^{\otimes 4}] = \sum_P \bra{0^n}U^\dagger P U\ket{0^n}^4$ are nonnegative. Thus $\Tr[Q(U\ketbra{0^n}{0^n}U^\dagger)^{\otimes 4}] \ge 2^{n-t_s}$ holds for every branch $s$. Averaging over $s$ and $U \sim \mathcal{E}$ (with $\mathbb{E}[t_s] = \mathbb{E}[t]$) and applying Jensen's inequality gives the lower bound
\begin{equation}
\mathbb{E}_{U\sim\mathcal{E}}\Tr\!\left[Q\bigl(U\ketbra{0^n}{0^n}U^\dagger\bigr)^{\otimes 4}\right] \ge \mathbb{E}\bigl[2^{n-t_s}\bigr] \ge 2^{n - \mathbb{E}[t]}.
\end{equation}

On the other hand, since $\mathcal{E}$ is an $\varepsilon$-relative-error approximate unitary $k$-design with $k \ge 4$ and $Q \ge 0$, its expectation is at most $(1+\varepsilon)$ times the Haar value. Using the Haar average $\mathbb{E}_{U\sim H}\Tr[Q(U\ketbra{0^n}{0^n}U^\dagger)^{\otimes 4}] = 4d/(d+3)$~\cite{Leone2022SRE}, we obtain the upper bound
\begin{equation}
\mathbb{E}_{U\sim\mathcal{E}}\Tr\!\left[Q\bigl(U\ketbra{0^n}{0^n}U^\dagger\bigr)^{\otimes 4}\right] \le (1+\varepsilon)\frac{4d}{d+3} < 4(1+\varepsilon).
\end{equation}
Combining the two bounds gives $2^{n - \mathbb{E}[t]} \le 4(1+\varepsilon)$, which proves $\mathbb{E}[t] \ge n - \log\bigl(4(1+\varepsilon)\bigr)$.
\end{proof}

Now, we combine Theorem~\ref{thm:conversion} with the gluing lemma to obtain the 1D quadruply optimal unitary $k$-design, achieving the optimality of both depth and $T$-gate count. For completeness, we first provide the gluing lemma below.

\begin{lemma}[Gluing lemma~\cite{Schuster2025Gluing}]\label{lem:gluing}
Let $0 < \varepsilon \le 1$. Consider a two-layer brickwork ensemble $\mathcal{E}$ on an $n$-qubit 1D line formed by two staggered layers of independent local unitaries on $2\xi$-qubit patches with overlap $\xi$. If each local unitary is drawn from an $(\varepsilon/n)$-relative-error approximate unitary $k$-design on $2\xi$ qubits, then $\mathcal{E}$ has twice the depth of a single patch and forms an $\varepsilon$-relative-error approximate unitary $k$-design on $n$ qubits whenever $\xi \ge \log(nk^2/\varepsilon)$.
\end{lemma}

\begin{theorem}[One-dimensional quadruply optimal unitary $k$-design]\label{thm:1d}
For any $n$-qubit system, there exists a constant $c > 0$ such that for all $k \ge 4$, $0 < \varepsilon \le 1$, and $k + \log(n/\varepsilon) \le cn$, an $\varepsilon$-relative-error approximate unitary $k$-design can be explicitly constructed using gates local in a $1D$ geometry and no ancillas, with circuit depth of $\cO(k + \log(n/\varepsilon))$, elementary gate count $\cO(n[k + \log(n/\varepsilon)])$, and $T$-gate count $\cO(n)$.
\end{theorem}

\begin{proof}
Choose $\xi = \Theta(k + \log(n/\varepsilon))$ large enough so that $2\xi \ge C_0 k$ (with $C_0$ from Theorem~\ref{thm:conversion}), $\xi \ge \log(nk^2/\varepsilon)$, and $2^{k - 2\xi + 4} \le \varepsilon/n$. Taking $c > 0$ sufficiently small ensures $2\xi \le n$. By Lemma~\ref{lem:gluing}, two staggered layers of independent $2\xi$-qubit $(\varepsilon/n)$-relative-error $k$-designs form an $\varepsilon$-relative-error $k$-design on $n$ qubits.

We implement each $2\xi$-qubit patch via Theorem~\ref{thm:conversion} with a uniformly random $2\xi$-qubit Clifford $C$. On a 1D line without ancillas, $C$ compiles in $\cO(\xi)$ depth and $\cO(\xi^2)$ elementary Clifford gates~\cite{Bravyi2021Hadamard}, while the local blocks add $\cO(k)$ depth, $\cO(\xi k)$ elementary gates, and $\cO(\xi)$ $T$ gates. Running the $\cO(n/\xi)$ parallel patches in each of the two layers (handling boundary patches as in Ref.~\cite{liu2026almostquadruplyoptimalunitary}) yields depth $\cO(\xi) = \cO(k + \log(n/\varepsilon))$, elementary gate count $\cO(n\xi) = \cO(n[k + \log(n/\varepsilon)])$, $T$-gate count $\cO(n)$, and zero ancillas.
\end{proof}

\section{Discussion}\label{sec:discussion}
We have constructed a magic-optimal conversion from a Clifford $k$-design to a relative-error approximate unitary $k$-design using a linear number of $T$ gates independent of $k$, together with a matching $\Omega(n)$ lower bound for general adaptive Clifford+$T$ circuits at $k \ge 4$. Combined with the one-dimensional gluing lemma, this yields an ancilla-free 1D quadruply optimal unitary $k$-design for $k + \log(n/\varepsilon) \le cn$, achieving optimal depth scaling in $n$, $k$, and $\varepsilon$ along with optimal $T$-gate counts, and closing the problem in this regime. Our construction also has constant $T$-depth, since the non-Clifford gates within each round of the diagonal phase sampler can be applied in parallel and the number of rounds is independent of both $n$ and $k$.

Several open questions remain. First, our construction requires $k + \log(n/\varepsilon) \le cn$ and thus restricts the design order to $k = \cO(n)$. For general architectures, achieving quadruply optimal designs at higher orders $k \gg n$ requires a different global construction. Second, extending our results to higher spatial dimensions and all-to-all connectivity is a direct next step. Because our conversion flanks a Clifford $k$-design with disjoint 1D blocks of size $\Theta(k)$, it applies to any geometry that embeds disjoint 1D intervals. Achieving optimal $T$-gate count in higher dimensions for design generation therefore reduces to constructing efficient Clifford $k$-designs.

Finally, our diagonal sampler shows that organizing non-Clifford operations into structured controlled-$S$ and Toffoli layers reproduces Haar moments with far fewer magic gates than unstructured single-qubit doping~\cite{Leone2026NonClifford}. Designing similar structured circuits to compress non-Clifford resources in pseudorandom unitaries and other quantum algorithms warrants further study. For practical implementations, implementing controlled-$S$ and Toffoli gates directly in fault-tolerant architectures rather than decomposing them into $T$ gates would further reduce resource overhead.

\begin{acknowledgments}
The author thanks Jonas Helsen for discussions on the optimal non-Clifford cost of constructing relative-error approximate unitary designs. This work originated from the author's observation that the $T$-gate count of the construction in Ref.~\cite{liu2026almostquadruplyoptimalunitary} might be further reduced. During several exchanges with the author, the generative AI tools proposed an initial construction using $\cO(n)$ $T$ gates. With further assistance from these tools, the author simplified the construction and combined it with the framework developed in Ref.~\cite{liu2026almostquadruplyoptimalunitary} to obtain the quadruply optimal unitary designs presented here. The author also used generative AI tools to better understand the results and simplify the proofs. The author has verified all AI-assisted content and takes full responsibility for the manuscript. The author acknowledges support from the National Natural Science Foundation of China (Grant No.~12575023), the Quantum Science and Technology-National Science and Technology Major Project (Grants No.~2021ZD0300804 and No.~2021ZD0300702), the CCF-QuantumCtek Superconducting Quantum Computing Special Cooperation Program (Grant No.~CCF-QC2025005), and the Turing AI Institute of Nanjing (Grant No.~TR-IIIS 002).
\end{acknowledgments}

\appendix
\section{Proof of Proposition~\ref{prop:local}}\label{sec:local-proof}
In this Appendix, we prove Proposition~\ref{prop:local}. Fix an interval length $\ell \ge Lk$ (with $d_\ell = 2^\ell$) and a non-permutation Clifford commutant element $T \in \Sigma_{k,k} \setminus S_k$. Write $\delta = \delta(\overline{T}) \ge 1$ and $\lambda = \lambda(\delta) = \max\{1, \delta/7\}$. Our goal is to bound the operator norm
\begin{equation}\label{eq:target-local}
f_\ell(T) = \left\|\Phi_{\mathcal{E}_{v,\ell}}^{(k)}(R(T))\right\|_\infty = \left\|\Phi_C^{(k)}\bigl((\Phi_D^{(k)} \circ \mathcal{H}_\ell \circ \Phi_D^{(k)})(R(T))\bigr)\right\|_\infty.
\end{equation}

The proof proceeds in three parts. First, in Appendix~\ref{sec:diag-multiplier}, we compute how a single diagonal layer $\Phi_D^{(k)}$ acts entrywise in the computational basis and reduce its effect to a scalar multiplier $w(V)$ on subspaces $V \subseteq T$, stating its exponential decay in Lemma~\ref{lem:diagonal}. Second, in Appendix~\ref{sec:diag-proof}, we prove Lemma~\ref{lem:diagonal} via coding rigidity (Lemma~\ref{lem:rigidity}) and an independent-row phase average (Lemma~\ref{lem:beta}). Third, in Appendix~\ref{sec:combine-layers}, we combine the Clifford projection, the Hadamard Fourier cancellation, and the two diagonal layers to bound Eq.~\eqref{eq:target-local} and complete the proof of Proposition~\ref{prop:local}.

\subsection{Action of the diagonal twirl and its multiplier}\label{sec:diag-multiplier}
Recall that the nonzero entries of $R(T)$ satisfy $V(Z) \subseteq T$ by Eq.~\eqref{eq:R-indicator}. Here, we explore the action of $\Phi_D^{(k)}$ on such a subspace $V\subseteq T$. For any computational-basis diagonal unitary $D\ket{x} = \omega(x)\ket{x}$ ($|\omega(x)| = 1$) and any operator $M$ on $\ell k$ qubits, the $k$-fold twirl rescales each computational-basis entry without mixing entries:
\begin{equation}\label{eq:diagonal-multiplier}
\Phi_D^{(k)}(M)[Z] = \mathbb{E}_{D \sim \mathcal{D}_\ell}\!\left[\prod_{\alpha=1}^k \omega(x_\alpha)\,\omega(y_\alpha)^{-1}\right] M[Z],
\end{equation}
where $x_\alpha, y_\alpha \in \F_2^\ell$ and $Z = (z_1,\dots,z_\ell) \in (\F_2^{2k})^\ell$ is the row tuple of $\ketbra{x_1,\dots,x_k}{y_1,\dots,y_k}$ with 
\begin{equation}
z_j = \bigl((x_1)_j,\dots,(x_k)_j,\,(y_1)_j,\dots,(y_k)_j\bigr)
\end{equation}
and row span $V(Z) = \Span(z_1,\dots,z_\ell) \subseteq \F_2^{2k}$.

Consider one round $D_{\mathrm{round}}$ of $\mathcal{D}_\ell$ in Eq.~\eqref{eq:round-phase}. Viewing $Z$ as an $\ell \times 2k$ binary matrix with rows $z_1,\dots,z_\ell$, applying $U_G\ket{x} = \ket{Gx}$ across all $k$ copies maps $Z \mapsto Z' = GZ$, with rows
\begin{equation}
z'_j = \sum_{l=1}^\ell G_{jl} z_l \in V(Z) \quad (j = 1,\dots,\ell).
\end{equation}
For uniformly random $G \in \mathrm{GL}(\ell,\F_2)$, the tuple $Z'$ is uniformly distributed over all $\ell$-tuples in $(\F_2^{2k})^\ell$ satisfying $V(Z') = V(Z)$. Hence the single-round multiplier depends only on the subspace $V = V(Z)$, which we denote by $w_1(V)$. Since $D \sim \mathcal{D}_\ell$ consists of $R_{\mathrm{rnd}}$ independent rounds,
\begin{equation}\label{eq:entrywise-w}
\Phi_D^{(k)}(M)[Z] = w(V(Z))\,M[Z], \quad w(V) := w_1(V)^{R_{\mathrm{rnd}}}.
\end{equation}
We now consider the estimation of $w_1(V)$. We evaluate the two phase factors of $D_{\mathrm{round}}$ in Eq.~\eqref{eq:round-phase} across $k$ copies for an entry $Z$ with $V(Z) = V \subseteq T \in \Sigma_{k,k}$. After $U_G^{\otimes k}$, the ket and bra bitstrings on copy $\alpha$ are $Gx_\alpha$ and $Gy_\alpha$, whose $j$-th bits across the $k$ copies form $z'_j = \bigl((Gx_1)_j,\dots,(Gx_k)_j,\,(Gy_1)_j,\dots,(Gy_k)_j\bigr) \in V$ in $Z' = GZ = (z'_1,\dots,z'_\ell)$. With $r = \lfloor \ell/5 \rfloor$, the accumulated phases are:
\begin{itemize}
\item \emph{Controlled-$S$ pairs.} Since $CS\ketbra{x_1x_2}{y_1y_2}CS^{\dagger} = i^{x_1x_2-y_1y_2}\ketbra{x_1x_2}{y_1y_2}$, each pair $(a_i, b_i)$ ($i = 1,\dots,r$) contributes
\begin{equation}\label{eq:cs-row}
\prod_{\alpha=1}^k i^{(Gx_\alpha)_{a_i}(Gx_\alpha)_{b_i} - (Gy_\alpha)_{a_i}(Gy_\alpha)_{b_i}} = i^{\wt(z'_{a_i} z'_{b_i})} = (-1)^{\wt(z'_{a_i} z'_{b_i})/2},
\end{equation}
where $\wt(z'_{a_i} z'_{b_i}) \equiv z'_{a_i} \cdot z'_{b_i} = 0 \pmod 2$ by Eq.~\eqref{eq:weight-product} and $T = T^\perp$.
\item \emph{Toffoli and random $CZ$ layer.} On each triple $(u_i, v_i, t_i)$ ($i = 1,\dots,r$), the Toffoli gate updates the $t_i$-th bit of $Gx_\alpha$ to $(Gx_\alpha)_{t_i} \oplus (Gx_\alpha)_{u_i}(Gx_\alpha)_{v_i}$ (and similarly for $Gy_\alpha$), giving the $k$-copy target vector
\begin{equation}\label{eq:target-row}
h_i = z'_{t_i} + z'_{u_i} z'_{v_i} \in \F_2^{2k}.
\end{equation}
Each $CZ$ gate on $\{i,j\} \in E(\Gamma)$ contributes $(-1)^{h_i \cdot h_j}$. Since $z'_{t_i}, z'_{u_i}, z'_{v_i} \in T = T^\perp$, we have $h_i \cdot h_i = z'_{t_i}\cdot z'_{t_i} + z'_{u_i}\cdot z'_{v_i} = 0$. Averaging over $\Gamma \sim G(r,1/2)$ gives
\begin{equation}\label{eq:cz-average}
\mathbb{E}_\Gamma\!\left[(-1)^{\sum_{\{i,j\}\in E(\Gamma)} h_i \cdot h_j}\right] = \prod_{1\le i<j\le r} \frac{1 + (-1)^{h_i \cdot h_j}}{2} = \mathbf{1}\{A \perp A\}, \quad A := \Span\{h_1,\dots,h_r\}.
\end{equation}
Only when all vectors $h_i$ are mutually orthogonal to each other, the phase remains $1$.
\end{itemize}

Multiplying Eqs.~\eqref{eq:cs-row} and~\eqref{eq:cz-average} yields the $\Gamma$-averaged phase
\begin{equation}\label{eq:round-multiplier}
\mu(z'_1,\dots,z'_\ell) := \left(\prod_{i=1}^r (-1)^{\wt(z'_{a_i} z'_{b_i})/2}\right) \mathbf{1}\{A \perp A\},
\end{equation}
and averaging over $G \sim \mathrm{GL}(\ell,\F_2)$ yields
\begin{equation}\label{eq:w1-def}
w_1(V) = \mathbb{E}_{V(Z') = V}\bigl[\mu(z'_1,\dots,z'_\ell)\bigr],
\end{equation}
where $Z' = (z'_1,\dots,z'_\ell)$ is uniform over all $\ell$-tuples in $V^\ell$ spanning $V$. Obtaining $w_1(V)$ then gives $w(V) = w_1(V)^{R_{\mathrm{rnd}}}$.

To bound Eq.~\eqref{eq:target-local}, we require $|w(V)|$ to decay exponentially in $\ell$ once $\dim V$ exceeds two thresholds: $k - \delta(\overline{T})/7$ (to produce decay in $\delta(\overline{T})$ from the first diagonal layer) and $k - m_T$ (to offset the defect-norm growth $\|R(T)\|_\infty = d_\ell^{m_T}$ at the second diagonal layer). This is established in the following lemma, proved in Appendix~\ref{sec:diag-proof}.

\begin{lemma}[Diagonal multiplier decay]\label{lem:diagonal}
For any fixed $B > 0$, choosing $R_{\mathrm{rnd}}$ and $L$ sufficiently large ensures that for all $\ell \ge Lk$, all $T \in \Sigma_{k,k}$, and all subspaces $V \subseteq T$,
\begin{align}
|w(V)| &\le d_\ell^{-B(\dim V + \delta(\overline{T})/7 - k)_+}, \label{eq:phase-delta}\\
|w(V)| &\le d_\ell^{-B(\dim V + m_T - k)_+}, \label{eq:phase-defect}
\end{align}
where $x_+ := \max\{x, 0\}$.
\end{lemma}

\subsection{Proof of Lemma~\ref{lem:diagonal}}\label{sec:diag-proof}
To prove Lemma~\ref{lem:diagonal}, we bound $|w_1(V)|$ in terms of $(\dim V - u_0)_+$ for $u_0 \in \{k - \delta(\overline{T})/7,\, k - m_T\}$, which involves two main challenges.

First, we must bound the dimension of subspaces on which $\mu$ in Eq.~\eqref{eq:round-multiplier} does not decay. Consider any subspace $S \subseteq T$ whose coordinatewise square $S^2 := \Span\{uv : u,v \in S\}$ satisfies $\wt(z) \equiv 0 \pmod 4$ for all $z \in S^2$. For any $x, y \in S^2$, we also have $x + y \in S^2$, so Eqs.~\eqref{eq:weight-sum} and~\eqref{eq:weight-product} yield $2(x \cdot y) \equiv 2\wt(xy) = \wt(x) + \wt(y) - \wt(x+y) \equiv 0 \pmod 4$, hence $x \cdot y = 0$ and $S^2 \perp S^2$. Then using $S \subseteq S^2$, every $Z' \in S^\ell$ has $\wt(z'_{a_i} z'_{b_i}) \equiv 0 \pmod 4$ and using $A \subseteq S^2$, $A \perp A$. This gives $\mu(Z') = 1$ and $w(S) = 1$ with no decay. Lemma~\ref{lem:diagonal} therefore requires $\dim S \le u_0$ for such subspace $S$. Conversely, this bound drives the decay rate in Lemma~\ref{lem:diagonal}: for any $W \subseteq T$, we will extract such a non-decaying subspace $S \subseteq W$. Since $S$ does not contribute to the phase decay, the decay rate will depend on the codimension $\dim W - \dim S$. So $\dim S \le u_0$ immediately forces the decay rate to scale with $\dim W - \dim S \ge \dim W - u_0$.

Second, the spanning constraint $V(Z') = V$ in Eq.~\eqref{eq:w1-def} correlates the rows $z'_1,\dots,z'_\ell$, preventing $\mu(Z')$ from factorizing directly.

We resolve these two issues in three steps:
\begin{enumerate}
\item \emph{Coding rigidity (Lemma~\ref{lem:rigidity}).} Show that every non-decaying subspace $S \subseteq T$ ($\wt|_{S^2} \equiv 0 \pmod 4$) satisfies $\dim S \le u_0$.
\item \emph{Independent-row average (Lemma~\ref{lem:beta}).} For any subspace $W \subseteq T$, relax the spanning constraint $V(Z') = W$ to $\ell$ i.i.d. uniform rows $Z' \in W^\ell$, and define $\beta(W) := \mathbb{E}_{Z' \in W^\ell}[\mu(Z')]$. Because the rows are independent, $\beta(W)$ factorizes cleanly, and Lemma~\ref{lem:rigidity} bounds $|\beta(W)|$ in terms of $(\dim W - u_0)_+$.
\item \emph{From $\beta(V)$ back to $w(V)$.} Grouping i.i.d. uniform tuples $Z' \in V^\ell$ by their span $W = V(Z') \subseteq V$ writes $\beta(V)$ as a weighted average of $w_1(W)$ over all subspaces $W \subseteq V$. Solving for the $W = V$ term bounds $|w_1(V)|$ by induction on $\dim V$, and taking $w(V) = w_1(V)^{R_{\mathrm{rnd}}}$ proves Lemma~\ref{lem:diagonal}.
\end{enumerate}

\subsubsection{Step 1: Coding rigidity}
To bound the dimension of any subspace $S \subseteq T$ whose coordinatewise square $E = S^2$ satisfies $\wt|_{E} \equiv 0 \pmod 4$, we use Kneser's inequality for binary linear codes, which relates the dimension of a coordinatewise product of two subspaces to its block-decomposition structure.

\begin{lemma}[Kneser's inequality for binary linear codes~{\cite[Theorem~3.3]{Mirandola2015Singleton}}]\label{lem:kneser}
Let $S\subseteq\F_2^N$ be a nonzero linear subspace and
let $\Omega=\supp(S)$. Restricting to the coordinates in
$\Omega$, define
\begin{equation}\label{eq:st-def}
\operatorname{St}(S^2)=\{a\in\F_2^\Omega:aS^2\subseteq S^2\}.
\end{equation}
Then
\begin{equation}\label{eq:kneser}
\dim S^2\geq 2\dim S-\dim\operatorname{St}(S^2).
\end{equation}
\end{lemma}

\begin{figure}[!htpb]
\centering
\resizebox{0.68\textwidth}{!}{%
\begin{tikzpicture}[
  x=1cm,y=1cm,font=\small,
  every node/.style={outer sep=0pt}]
  \fill[black!5] (7.35,0.20) rectangle (8.85,-2.60);
  \draw[draw=black!75,line width=.6pt] (0.80,0.20) rectangle (8.85,-2.60);
  \foreach \x in {1.75,2.70,3.55,5.45,6.20,7.35}{%
    \draw[draw=black!35,dashed,line width=.45pt] (\x,0.20)--(\x,-2.60);
  }
  \draw[draw=blue!55!black,fill=blue!8,line width=.65pt] (0.80,0.20) rectangle (1.75,-0.28);
  \node at (1.275,-0.04) {$E_1$};
  \draw[draw=blue!55!black,fill=blue!8,line width=.65pt] (1.75,-0.28) rectangle (2.70,-0.76);
  \node at (2.225,-0.52) {$E_2$};
  \node at (3.125,-0.92) {$\ddots$};
  \draw[draw=blue!55!black,fill=blue!8,line width=.65pt] (3.55,-1.15) rectangle (5.45,-1.85);
  \node at (4.50,-1.50) {$E_i$};
  \node at (5.825,-1.96) {$\ddots$};
  \draw[draw=blue!55!black,fill=blue!8,line width=.65pt] (6.20,-2.12) rectangle (7.35,-2.60);
  \node at (6.775,-2.36) {$E_g$};
  \node[black!65] at (5.25,-0.45) {$0$};
  \node[black!65] at (2.25,-2.05) {$0$};
  \node[black!65] at (8.10,-1.20) {$0$};
  \node[font=\footnotesize] at (1.275,0.44) {$\Omega_1$};
  \node[font=\footnotesize] at (2.225,0.44) {$\Omega_2$};
  \node[font=\footnotesize] at (3.125,0.44) {$\cdots$};
  \node[font=\footnotesize] at (4.50,0.44) {$\Omega_i$};
  \node[font=\footnotesize] at (5.825,0.44) {$\cdots$};
  \node[font=\footnotesize] at (6.775,0.44) {$\Omega_g$};
  \node[font=\footnotesize] at (8.10,0.44) {$\notin \Omega$};
  \draw[draw=black!75,line width=.6pt] (0.80,0.66)--(0.80,0.78)--(7.30,0.78)--(7.30,0.66);
  \node[font=\footnotesize,anchor=south] at (4.05,0.84) {$\Omega = \supp(E)$ ($g = \dim\operatorname{St}(E)$ disjoint blocks)};
  \draw[draw=black!75,line width=.6pt] (7.40,0.66)--(7.40,0.78)--(8.85,0.78)--(8.85,0.66);
  \node[font=\footnotesize,anchor=south] at (8.125,0.84) {$2k - |\Omega|$};
  \node[anchor=east] at (0.60,-1.20) {$E = \bigoplus_{i=1}^g E_i$};
  \draw[draw=black!75,fill=white,line width=.6pt] (0.80,-2.95) rectangle (8.85,-3.35);
  \draw[draw=teal!50!black,fill=teal!12,line width=.65pt] (3.55,-2.95) rectangle (5.45,-3.35);
  \node[font=\footnotesize,black!65] at (2.175,-3.15) {$0 \cdots 0$};
  \node[font=\footnotesize,teal!50!black] at (4.50,-3.15) {$1 \cdots 1$};
  \node[font=\footnotesize,black!65] at (7.15,-3.15) {$0 \cdots 0$};
  \node[anchor=east] at (0.60,-3.15) {$\mathbf{1}_{\Omega_i} \in \operatorname{St}(E)$};
\end{tikzpicture}%
}
\caption{Block-diagonal structure of $E = S^2$ induced by its stabilizer algebra $\operatorname{St}(E)$. Each basis mask $\mathbf{1}_{\Omega_i} \in \operatorname{St}(E)$ projects $E$ onto an irreducible block $E_i = \mathbf{1}_{\Omega_i} E$ supported on $\Omega_i$, while coordinates outside $\Omega = \supp(E)$ are identically zero.}
\label{fig:block-decomp}
\end{figure}
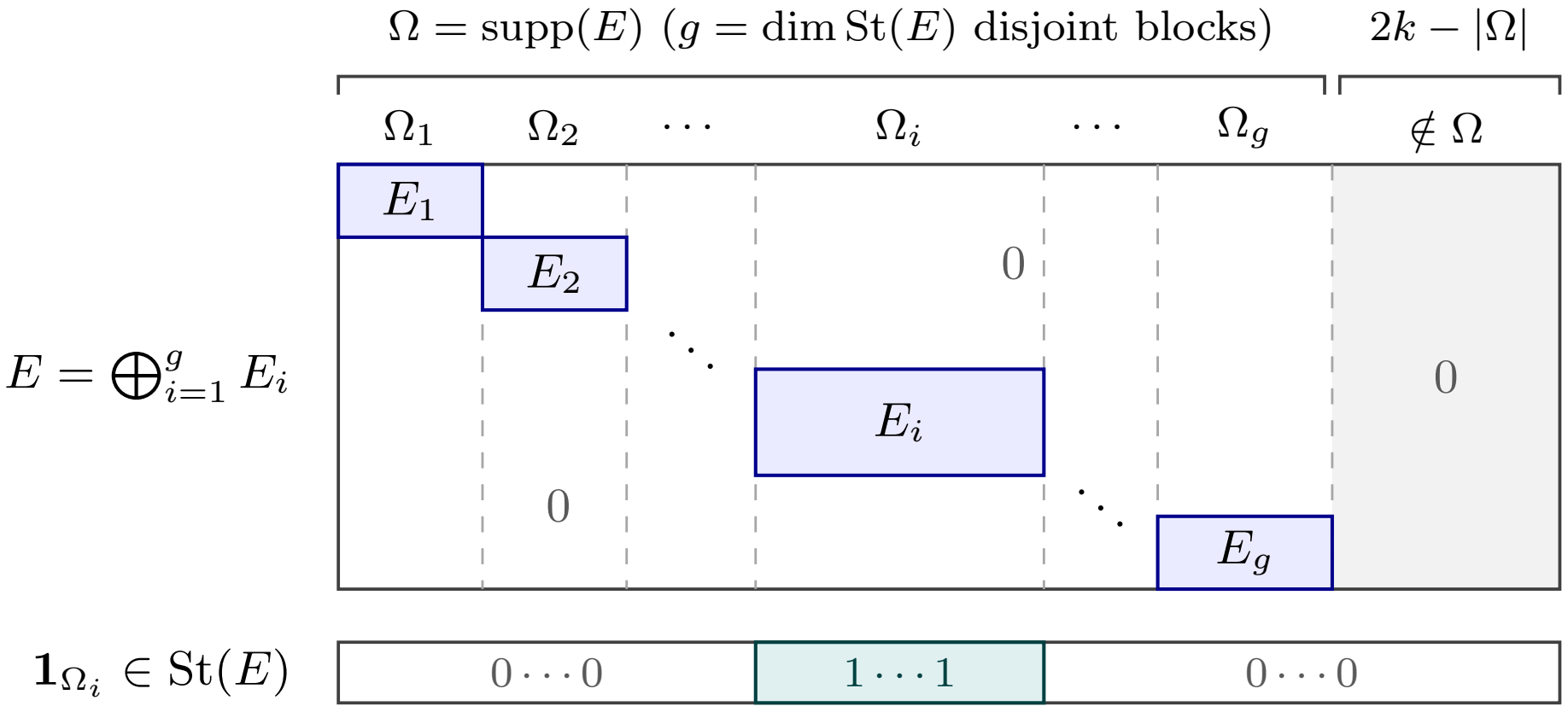

The stabilizer algebra $\operatorname{St}(C)$ of a subspace $C \subseteq \F_2^N$ (with support $\Omega = \supp(C)$) captures how $C$ decomposes into independent coordinate blocks, as illustrated in Fig.~\ref{fig:block-decomp}. Concretely, multiplying a vector $x \in C$ coordinatewise by a binary mask $a \in \F_2^\Omega$ keeps the coordinates in $\supp(a)$ and zeros out the rest. Thus $a \in \operatorname{St}(C)$ means that $C$ is closed under projecting onto $\supp(a)$.

Notice that $\operatorname{St}(C)$ always contains $0$ and $\mathbf{1}_\Omega$, and is closed under addition and coordinatewise multiplication: for any $a, b \in \operatorname{St}(C)$, linearity of $C$ gives $(a+b)C \subseteq aC + bC \subseteq C$ and $(ab)C = a(bC) \subseteq C$. Over $\F_2$, coordinatewise multiplication corresponds to intersecting supports ($\supp(ab) = \supp(a) \cap \supp(b)$), while adding $\mathbf{1}_\Omega$ takes complements in $\Omega$ ($\supp(\mathbf{1}_\Omega + a) = \Omega \setminus \supp(a)$). Consequently, the nonzero masks in $\operatorname{St}(C)$ with inclusion-minimal supports are the indicator vectors $\mathbf{1}_{\Omega_1}, \dots, \mathbf{1}_{\Omega_g}$ of a unique partition $\Omega = \Omega_1 \sqcup \cdots \sqcup \Omega_g$: distinct minimal supports must be disjoint (otherwise their product gives a smaller nonzero mask in $\operatorname{St}(C)$), and they cover all of $\Omega$ (otherwise $\mathbf{1}_\Omega + \sum_i \mathbf{1}_{\Omega_i} \in \operatorname{St}(C)$ would contain another minimal support). Moreover, for any $a \in \operatorname{St}(C)$ and each $i$, minimality of $\Omega_i$ forces $a\mathbf{1}_{\Omega_i} \in \{0, \mathbf{1}_{\Omega_i}\}$, so $a = a\mathbf{1}_\Omega = \sum_{i : \Omega_i \subseteq \supp(a)} \mathbf{1}_{\Omega_i}$. Thus $\{\mathbf{1}_{\Omega_1}, \dots, \mathbf{1}_{\Omega_g}\}$ is a basis of $\operatorname{St}(C)$ and $g = \dim\operatorname{St}(C)$.

Because $\mathbf{1}_{\Omega_i} C \subseteq C$ for every $i$ and $\sum_{i=1}^g \mathbf{1}_{\Omega_i} = \mathbf{1}_\Omega$, every $x \in C$ decomposes uniquely as $x = \sum_{i=1}^g \mathbf{1}_{\Omega_i} x$ with components $\mathbf{1}_{\Omega_i} x \in C_i \subseteq C$ supported on the disjoint blocks $\Omega_i$. Hence $C$ splits as the direct sum
\begin{equation}\label{eq:block-decomp}
C = \bigoplus_{i=1}^g C_i, \quad C_i := \mathbf{1}_{\Omega_i} C \subseteq \F_2^{\Omega_i},
\end{equation}
meaning $C$ admits a block-diagonal generator matrix once the coordinates are grouped by blocks (Fig.~\ref{fig:block-decomp}). Each block $C_i$ is irreducible, where $\operatorname{St}(C_i) = \{0, \mathbf{1}_{\Omega_i}\}$ and $\dim\operatorname{St}(C_i) = 1$.

In our setting, $E = S^2$ is self-orthogonal ($E \perp E$), so $\dim E \le k$. Applying Lemma~\ref{lem:kneser} directly links $\dim S$ to the block count $g = \dim\operatorname{St}(E)$:
\begin{equation}
2\dim S - g \le \dim E \le k
\quad \Longrightarrow \quad
\dim S \le \frac{k + g}{2}.
\end{equation}
Viewing $S$ and $E = S^2$ as binary linear codes, this inequality reflects a \emph{coding rigidity} phenomenon: requiring $\wt|_{S^2} \equiv 0 \pmod 4$ keeps $S^2$ self-orthogonal and severely restricts how large $S$ can be unless $E$ splits into many disjoint blocks with a large $g$, which rigidly forces the commutant element $T$ to be close to a permutation subspace with a small $\delta(\overline{T})$ and to have small defect dimension $m_T$. The following lemma makes this quantitative. 

\begin{lemma}[Coding rigidity]\label{lem:rigidity}
Let $S \subseteq T \in \Sigma_{k,k}$ have codimension $r_0 = k - \dim S$, and set $E := S^2 = \Span\{uv : u,v \in S\}$. If $\wt(z) \equiv 0 \pmod 4$ for every $z \in E$, then
\begin{equation}\label{eq:rigidity}
\delta(\overline{T}) \le 7 r_0, \quad m_T \le r_0.
\end{equation}
\end{lemma}

\begin{proof}
If $S = \{0\}$, then $r_0 = k$ and both bounds hold trivially ($\delta(\overline{T}) \le k$ and $m_T \le k$). Assume henceforth that $S \ne \{0\}$. As noted above, $\wt|_{E} \equiv 0 \pmod 4$ implies $\forall x, y\in E$, $2(x \cdot y) \equiv 2\wt(xy) = \wt(x) + \wt(y) - \wt(x+y) \equiv 0 \pmod 4$, hence $x \cdot y = 0$. Thus, $E \perp E$, and $\dim E \le k$. Moreover, $z^2 = z$ over $\F_2$ implies $S \subseteq E$, so $E \ne \{0\}$.

Apply the block decomposition in Eq.~\eqref{eq:block-decomp} to $E$, letting $\Omega = \supp(E) = \Omega_1 \sqcup \cdots \sqcup \Omega_g$ with $g = \dim\operatorname{St}(E)$ and block sizes $N_i := |\Omega_i|$. Define $E_i := \mathbf{1}_{\Omega_i} E$ and $S_i := \mathbf{1}_{\Omega_i} S$, so $E = \bigoplus_{i=1}^g E_i$. Note that we have $\mathbf{1}_{\Omega_i}(uv) = (\mathbf{1}_{\Omega_i}u)(\mathbf{1}_{\Omega_i}v)$ for all $u,v \in S$, which gives $E_i = \mathbf{1}_{\Omega_i} S^2 = S_i^2$. Furthermore, $S \subseteq E$ implies every $x \in S$ is supported on $\Omega$, so $x = \mathbf{1}_\Omega x = \sum_{i=1}^g \mathbf{1}_{\Omega_i} x$ and hence
\begin{equation}
E = \bigoplus_{i=1}^g E_i, \quad E_i = S_i^2, \quad S \subseteq \bigoplus_{i=1}^g S_i.
\end{equation}

Since $\Omega_i$ is a nonempty subset of $\supp(E)$, some $z \in E$ is nonzero on $\Omega_i$, giving $\mathbf{1}_{\Omega_i} z \in E_i \setminus \{0\}$. Thus, $E_i \ne \{0\}$ and $S_i \ne \{0\}$. Moreover, every vector in $E_i$ lies in $E$ and vanishes outside $\Omega_i$, $E_i$ directly inherits $\wt|_{E_i} \equiv 0 \pmod 4$ and self-orthogonality ($E_i \perp E_i$) inside $\F_2^{\Omega_i}$, while $\dim\operatorname{St}(E_i) = 1$. Self-orthogonality in $\F_2^{\Omega_i}$ ($E_i \subseteq E_i^\perp$) gives $2\dim E_i \le N_i$, so $\dim E_i \le \lfloor N_i/2 \rfloor$ and in particular $N_i \ge 2$ (since $\dim E_i \ge 1$). Applying Lemma~\ref{lem:kneser} to $E_i = S_i^2$ with $\dim\operatorname{St}(E_i) = 1$ yields
\begin{equation}\label{eq:rigidity-blocks}
2\dim S_i - 1 \le \dim E_i \le \lfloor N_i/2 \rfloor.
\end{equation}

Now we show $\delta(\overline{T}) \le 7r_0$. The key idea is to show that most of blocks $S_i$ have dimension $2$ and can be viewed as a part of permutation subspace. The only difference falls outside the size-$2$ blocks ($N_i = 2$), where the dimension can be bounded. This implies that $S$ and $T$ are close to the permutation operators and gives the upper bound of $\delta(\overline{T})$.

Applying Lemma~\ref{lem:kneser} globally to $E = S^2$ with $\dim S = k - r_0$ and $\dim E \le k$ lower-bounds the number of blocks:
\begin{equation}\label{eq:g-lower}
g = \dim\operatorname{St}(E) \ge 2\dim S - \dim E \ge 2(k - r_0) - k = k - 2r_0.
\end{equation}
Consider any size-$2$ block. The only nonzero self-orthogonal vector in $\F_2^2$ is $(1,1)$, so $E_i = \Span\{\mathbf{1}_{\Omega_i}\}$ and $\mathbf{1}_{\Omega_i} \in E$. Because $\wt(\mathbf{1}_{\Omega_i}) \equiv 0 \pmod 4$, the two coordinates of $\Omega_i$ cannot both be ket coordinates (which gives $\wt = +2$) or both be bra coordinates (which gives $\wt = -2$). Hence every size-$2$ block pairs one ket coordinate with one bra coordinate. Since $S_i \ne \{0\}$ and $S_i \subseteq E_i$, we have $S_i = E_i = \Span\{\mathbf{1}_{\Omega_i}\}$, so $\mathbf{1}_{\Omega_i} z \in \{0, \mathbf{1}_{\Omega_i}\}$ for every $z \in S$. That is, the two coordinates of $z$ are always equal on these size-$2$ blocks.

Now we count the coordinates of $z\in S$ outside the size-$2$ blocks. We call these coordinates \emph{unmatched}. These consist of the $2k - |\Omega|$ coordinates outside $\Omega$ together with all coordinates in blocks of size $N_i \ge 3$. Since $N_i \ge 2$ for all $i$, we have $\sum_{i : N_i \ge 3} (N_i - 2) = \sum_{i=1}^g (N_i - 2) = |\Omega| - 2g$. Using $N_i \le 3(N_i - 2)$ for every $N_i \ge 3$ together with Eq.~\eqref{eq:g-lower}, the total number of unmatched coordinates is at most 
\begin{equation}
(2k - |\Omega|) + \sum_{i : N_i \ge 3} N_i \le 3(2k - |\Omega|) + 3\sum_{i : N_i \ge 3} (N_i - 2) = 3(2k - 2g) \le 12 r_0.
\end{equation}
Because each size-$2$ block pairs one ket coordinate with one bra coordinate, the unmatched coordinates split equally between the ket and bra sides, leaving $m \le 6r_0$ unmatched coordinates on each side. Pairing the unmatched ket and bra coordinates arbitrarily extends the size-$2$ block pairings to a permutation $\pi \in S_k$, where $(\pi u)_{\pi(\alpha)} = u_\alpha$. By definition, a vector $z = (u, v) \in \F_2^{2k}$ lies in $T_\pi = \{(u, \pi u) : u \in \F_2^k\}$ if and only if $u_\alpha + v_{\pi(\alpha)} = 0$ for all $\alpha \in \{1,\dots,k\}$. For every $z = (u, v) \in S$, this equality already holds on all matched (size-$2$ block) ket coordinates, so membership in $T_\pi$ depends only on the $m$ unmatched ket coordinates. Equivalently, $S \cap T_\pi = \ker(L)$ for the linear map $L : S \to \F_2^m$ defined by $L(u,v) = \bigl(u_\alpha + v_{\pi(\alpha)}\bigr)_{\alpha\text{ unmatched}}$. By the rank-nullity theorem and $S \subseteq T$,
\begin{equation}
\dim(T \cap T_\pi) \ge \dim(S \cap T_\pi) = \dim S - \operatorname{rank}(L) \ge \dim S - m \ge \dim S - 6r_0 = k - 7r_0,
\end{equation}
which gives $\delta(\overline{T}) \le \delta(T, T_\pi) = k - \dim(T \cap T_\pi) \le 7r_0$.

Now we show $m_T \le r_0$. Equivalently, we show $\dim S \le k - m_T$. Note that $\dim S \le k/2$ already implies $\dim S \le k - m_T$, since $m_T \le k/2$. We only analyze the case where $\dim S > k/2$. The key idea is that $\dim S$ can exceed $k/2$ only if there are many ``heavy'' blocks with $\dim S_i > N_i/4$. We show that every heavy block must have size $N_i \equiv 2 \pmod 4$ and contributes a ket component that restricts the size of the left defect subspace $N_L(T)$. Thus, a larger $\dim S$ forces more heavy blocks, which upper-bounds $m_T$.

Specifically, Eq.~\eqref{eq:rigidity-blocks} gives $\dim S_i \le (\lfloor N_i/2 \rfloor + 1)/2$. Checking $N_i \pmod 4$ (with $E_i^\perp$ denoting the dual of $E_i$ inside $\F_2^{\Omega_i}$):
\begin{itemize}
\item \emph{$N_i = 4h$ or $4h+1$.} Then $\lfloor N_i/2 \rfloor = 2h$, so $\dim S_i \le h \le N_i/4$. The block is not heavy.
\item \emph{$N_i = 4h+3$.} Since $\dim S_i > N_i/4$, a heavy block would have $\dim S_i = h + 1$. Since $2\dim S_i - 1 \le \dim E_i \le \lfloor N_i/2 \rfloor$, $\dim E_i = 2h + 1$, and $\dim E_i^\perp = N_i - \dim E_i = 2h + 2$. Every $x \in E_i$ satisfies $x \cdot x = 0$ and thus has even weight, so $x \cdot \mathbf{1}_{\Omega_i} = 0$, giving $\mathbf{1}_{\Omega_i} \in E_i^\perp$. Since $|\mathbf{1}_{\Omega_i}| = 4h+3$ is odd, $\mathbf{1}_{\Omega_i} \notin E_i$, and hence $E_i^\perp = E_i \oplus \Span\{\mathbf{1}_{\Omega_i}\}$. Setting $\widetilde{S}_i := S_i \oplus \Span\{\mathbf{1}_{\Omega_i}\}$ gives $\dim \widetilde{S}_i = h + 2$ and $\widetilde{S}_i^2 = E_i \oplus \Span\{\mathbf{1}_{\Omega_i}\} = E_i^\perp$ (using $S_i \subseteq E_i$ and $\mathbf{1}_{\Omega_i} x = x$ on $\Omega_i$). Moreover, for any $a \in \F_2^{\Omega_i}$, $(a E_i^\perp) \cdot E_i = E_i^\perp \cdot (a E_i)$, so $a E_i^\perp \subseteq E_i^\perp \iff a E_i \subseteq E_i$; thus $\operatorname{St}(E_i^\perp) = \operatorname{St}(E_i)$ has dimension $1$. Lemma~\ref{lem:kneser} on $E_i^\perp = \widetilde{S}_i^2$ then gives $\dim E_i^\perp \ge 2(h+2) - 1 = 2h + 3$, a contradiction. Hence no block of size $4h+3$ is heavy.
\item \emph{$N_i = 4h+2$.} A heavy block must have $\dim S_i = h + 1 = N_i/4 + 1/2$ and $\dim E_i = 2h + 1 = N_i/2$. Since $E_i \subseteq E_i^\perp$ and $\dim E_i^\perp = N_i - \dim E_i = \dim E_i$, we have $E_i = E_i^\perp$, so $\mathbf{1}_{\Omega_i} \in E_i$. We must also have $\mathbf{1}_{\Omega_i} \in S_i$: otherwise $S_i \oplus \Span\{\mathbf{1}_{\Omega_i}\}$ has dimension $h + 2$ and square $E_i$, contradicting Lemma~\ref{lem:kneser} ($\dim E_i \ge 2(h+2) - 1 = 2h+3$). Writing $p_i$ and $q_i$ for the numbers of ket and bra coordinates in $\Omega_i$, we have $p_i + q_i = N_i \equiv 2 \pmod 4$ and $p_i - q_i = \wt(\mathbf{1}_{\Omega_i}) \equiv 0 \pmod 4$; adding gives $2p_i \equiv 2 \pmod 4$, so $p_i$ and $q_i$ are odd.
\end{itemize}

Let $a$ be the number of heavy blocks, and set $c_0 := \dim\bigl(\bigoplus_{i=1}^g S_i\bigr) - \dim S \ge 0$. Since every block satisfies $\dim S_i \le N_i/4 + \frac{1}{2}\mathbf{1}\{\text{block } i \text{ is heavy}\}$, summing over $i = 1, \dots, g$ and using $|\Omega| \le 2k$ gives
\begin{equation}\label{eq:heavy-count}
\dim S + c_0 = \sum_{i=1}^g \dim S_i \le \frac{|\Omega|}{4} + \frac{a}{2} \le \frac{k + a}{2} \implies 2\dim S - k \le a - 2c_0.
\end{equation}
Let $K := \Span\{\mathbf{1}_{\Omega_i} : \text{block } i \text{ is heavy}\} \subseteq \bigoplus_{i=1}^g S_i$. Because the blocks $\Omega_i$ are disjoint, $\dim K = a$. Since $S$ has codimension $c_0$ in $\bigoplus_{i=1}^g S_i$, the intersection $K \cap S$ has codimension at most $c_0$ in $K$. That is, 
\begin{equation}
\dim K - \dim (K\cap S)\leq \dim (\bigoplus_{i=1}^g S_i) - \dim S = c_0.
\end{equation}

Consider the ket projection $\pi_{\mathrm{ket}}(u, v) = u$ from $\F_2^{2k}$ to $\F_2^k$, and set $P := \pi_{\mathrm{ket}}(K \cap S) \subseteq \pi_{\mathrm{ket}}(K)$. For heavy blocks, the projected indicators $e_i := \pi_{\mathrm{ket}}(\mathbf{1}_{\Omega_i}) \in \F_2^k$ have pairwise disjoint supports of odd size $p_i$, so they satisfy
\begin{equation}
e_i \cdot e_j = \delta_{ij}.
\end{equation}
In particular, $\{e_i\}$ is linearly independent, so $\pi_{\mathrm{ket}}$ is injective on $K$ and $\dim P = \dim(K \cap S) \ge a - c_0$.

We now compare $P$ and $N_L(T)$ inside $N_L(T)^\perp \subseteq \F_2^k$:
\begin{itemize}
\item \emph{Both $P$ and $N_L(T)$ lie in $N_L(T)^\perp$.} For any $(u, v) \in K \cap S \subseteq T$ and $w \in N_L(T)$ (meaning $(w, 0) \in T$), self-duality $T = T^\perp$ gives $u \cdot w = (u, v) \cdot (w, 0) = 0$, so $P \subseteq N_L(T)^\perp$. Similarly, $N_L(T) \oplus 0 \subseteq T = T^\perp$ gives $N_L(T) \subseteq N_L(T)^\perp$. Hence $P + N_L(T) \subseteq N_L(T)^\perp$.
\item \emph{Upper-bounding $\dim(P \cap N_L(T))$.} Since $P \subseteq N_L(T)^\perp$, we have $N_L(T) \subseteq P^\perp$, and therefore $P \cap N_L(T) \subseteq \pi_{\mathrm{ket}}(K) \cap P^\perp$. By definition, $\pi_{\mathrm{ket}}(K) \cap P^\perp$ selects all $x \in \pi_{\mathrm{ket}}(K)$ orthogonal to $P$, i.e., satisfying the $d := \dim P$ linear equations $x \cdot b_1 = \cdots = x \cdot b_d = 0$ for a basis $\{b_1,\dots,b_d\}$ of $P$. These $d$ equations are linearly independent on $\pi_{\mathrm{ket}}(K)$. Subtracting these $\dim P$ independent linear equations from $\dim \pi_{\mathrm{ket}}(K) = a$ yields
\begin{equation}
\dim\bigl(P \cap N_L(T)\bigr) \le \dim\bigl(\pi_{\mathrm{ket}}(K) \cap P^\perp\bigr) = a - \dim P.
\end{equation}
\end{itemize}
Counting dimensions in $P + N_L(T) \subseteq N_L(T)^\perp$ (with $\dim N_L(T) = m_T$ and $\dim N_L(T)^\perp = k - m_T$) yields
\begin{equation}
k - m_T \ge \dim\bigl(P + N_L(T)\bigr) = \dim P + m_T - \dim\bigl(P \cap N_L(T)\bigr) \ge 2\dim P - a + m_T.
\end{equation}
Rearranging and using $\dim P \ge a - c_0$ together with Eq.~\eqref{eq:heavy-count} gives
\begin{equation}
2\dim S - k \le a - 2c_0 \le 2\dim P - a \le k - 2m_T,
\end{equation}
which yields $m_T \le k - \dim S = r_0$.
\end{proof}

\subsubsection{Step 2: Independent-row phase average}

For any subspace $W \subseteq T$, define the independent-row phase average
\begin{equation}\label{eq:beta-def}
\beta(W) := \mathbb{E}_{z_1,\dots,z_\ell \text{ i.i.d. uniform in } W}\bigl[\mu(z_1,\dots,z_\ell)\bigr].
\end{equation}
Because the $r = \lfloor \ell/5 \rfloor$ pairs $(a_i, b_i)$ and $r$ triples $(u_i, v_i, t_i)$ act on disjoint qubits and the rows $z_1,\dots,z_\ell$ are independent, Eq.~\eqref{eq:round-multiplier} factorizes into
\begin{equation}\label{eq:beta-factor}
\beta(W) = \gamma(W)^r \Pr(A \perp A), \quad \gamma(W) := \mathbb{E}_{a,b \in W}\bigl[(-1)^{\wt(ab)/2}\bigr],
\end{equation}
where $A = \Span\{h_1,\dots,h_r\}$ with $h_i = t_i + u_i v_i$ for i.i.d. uniform $t_i, u_i, v_i \in W$. We have the following upper bound of $|\beta(W)|$ shown below.

\begin{lemma}[Independent-row phase average]\label{lem:beta}
There exist constants $c \in (0, 1/2]$ and $L > 0$ such that for all $\ell \ge Lk$, all $T \in \Sigma_{k,k}$, and all subspaces $W \subseteq T$,
\begin{equation}
|\beta(W)| \le d_\ell^{-c(\dim W - u_0)_+}, \quad u_0 \in \bigl\{k - \delta(\overline{T})/7,\, k - m_T\bigr\}.
\end{equation}
\end{lemma}

The key idea of the proof is that the farther $T$ is from a permutation with large $\delta(\overline{T})$ and $m(T)$, the faster $|\beta (W)|$ decays. Indeed, we found that if $|\beta(W)|$ decays slowly, meaning both factors in Eq.~\eqref{eq:beta-factor} stay large, then we can shrink $W$ with little dimension loss to a large subspace $S \subseteq W$ satisfying $\wt|_{S^2} \equiv 0 \pmod 4$. By coding rigidity (Lemma~\ref{lem:rigidity}), such a large $S$ is only possible when $T$ is close to a permutation subspace and $m_T$ is small. This would reduce to that $u_0$ is large and $\dim W \leq u_0$. Therefore, whenever $\dim W$ exceeds $u_0$, $|\beta(W)|$ cannot decay slowly, and we show it decays exponentially in $\dim W - u_0$. To extract $S$, we use Lampert's slice-rank bound for trilinear forms over $\F_2$.

\begin{lemma}[Trilinear slice-rank bound~{\cite[Theorem~1.2]{lampert2025slicerankanalyticrank}}]\label{lem:slice-rank}
Let $U_1, U_2, U_3$ be finite-dimensional vector spaces over $\F_2$, and let $f : U_1 \times U_2 \times U_3 \to \F_2$ be a trilinear form with $\mathbb{E}_{x_1, x_2, x_3}[(-1)^{f(x_1, x_2, x_3)}] = 2^{-j}$. Then $f$ can be written as a sum of $s = \cO(j)$ terms, each of the form $\alpha(x_1) B_1(x_2, x_3)$, $\beta(x_2) B_2(x_1, x_3)$, or $\gamma(x_3) B_3(x_1, x_2)$, where $\alpha, \beta, \gamma$ are linear forms and $B_1, B_2, B_3$ are bilinear forms.
\end{lemma}

\begin{proof}[Proof of Lemma~\ref{lem:beta}]
From Eq.~\eqref{eq:beta-factor}, $|\beta(W)| = |\gamma(W)|^r \Pr(A \perp A)$ is a product of two factors, and we want it to decay exponentially in $r(\dim W - u_0)$. To track the decay rate of each factor, define
\begin{equation}
g := -\log |\gamma(W)|, \quad j(A) := -\log \Pr_{u,v \in W}(uv \in A)
\end{equation}
for any subspace $A \subseteq \F_2^{2k}$. Here $g$ is the per-copy decay rate of the first factor ($|\gamma(W)|^r = 2^{-rg}$). For $j(A)$, since $A = \Span\{h_1,\dots,h_r\} \subseteq \F_2^{2k}$ has dimension at most $2k$, at most $2k$ of the vectors $h_i = t_i + u_i v_i$ are needed to span $A$, forcing the remaining $r - 2k$ independent vectors to all land in $A$, each with probability at most $2^{-j(A)}$. Thus the random span $A$ is exponentially unlikely to have a large value of $j(A)$.

Our main step is to show that self-orthogonality $A \perp A$ forces $g$ and $j(A)$ to satisfy a lower bound: there is an absolute constant $C_1 \ge 1$ such that whenever $\gamma(W) \ne 0$, every $A \perp A$ satisfies
\begin{equation}\label{eq:codim-jg}
\dim W - u_0 \le C_1\bigl(j(A) + g\bigr).
\end{equation}
Once Eq.~\eqref{eq:codim-jg} holds, whenever $\dim W > u_0$, either $g$ is large (making $|\gamma(W)|^r$ exponentially small) or $A \perp A$ forces $j(A)$ to be large. But a large $j(A)$ is exponentially unlikely, which makes $\Pr(A \perp A)$ exponentially small, as made precise below.

To prove Eq.~\eqref{eq:codim-jg}, note that the only tool bringing $u_0$ into the proof is coding rigidity (Lemma~\ref{lem:rigidity}), which gives $\dim S \le u_0$ for any subspace $S \subseteq W$ satisfying $\wt|_{S^2} \equiv 0 \pmod 4$. Therefore, if we can shrink $W$ down to such a subspace $S \subseteq W$ by discarding at most $\cO(j(A) + g)$ dimensions, we immediately obtain
\begin{equation}
\dim W - u_0 \le \dim W - \dim S = \cO\bigl(j(A) + g\bigr).
\end{equation}
We carry out this shrinking in two stages, $W \supseteq W_2 \supseteq S$:
\begin{itemize}
\item \emph{Part~1 ($W \to W_2$):} Using only that $uv$ frequently hits the self-orthogonal subspace $A$ (small $j(A)$), we restrict to a subspace $W_2 \subseteq W$ with $W_2^2 \perp W_2^2$, losing $\cO(j(A))$ dimensions.
\item \emph{Part~2 ($W_2 \to S$):} On $W_2$, self-orthogonality $W_2^2 \perp W_2^2$ turns $\frac{1}{2}\wt(uv) \bmod 2$ into a bilinear form. Slow decay of $\gamma(W)$ (small $g$) then forces this bilinear form to have low rank, letting us restrict further to a subspace $S \subseteq W_2$ on which it vanishes, i.e., $\wt|_{S^2} \equiv 0 \pmod 4$, losing at most $3g$ dimensions.
\end{itemize}

\emph{Part 1: Enforcing $W_2^2 \perp W_2^2$ (losing $\cO(j)$ dimensions).}
Fix $A \perp A$ and write $j = j(A)$. Since $\mathbb{E}_{\lambda \in A^\perp}[(-1)^{\lambda \cdot x}] = \mathbf{1}\{x \in A\}$, we can rewrite the hitting probability as the bias of the trilinear form $(u,v,\lambda) \mapsto \lambda \cdot (uv)$:
\begin{equation}\label{eq:char-sum}
2^{-j} = \Pr_{u,v \in W}(uv \in A) = \mathbb{E}_{u,v \in W,\ \lambda \in A^\perp}\bigl[(-1)^{\lambda \cdot (uv)}\bigr].
\end{equation}
Note that whenever $j > 0$, some product $uv$ lies outside $A$, so some $\lambda_0 \in A^\perp$ makes $(u,v) \mapsto \lambda_0 \cdot (uv)$ a nonzero bilinear form on $W$. Any nonzero bilinear form over $\F_2$ equals $1$ on at least $1/4$ of pairs (at least half of $u$ give a nonzero linear functional in $v$, which equals $1$ on half of $v$), so $2^{-j} \le \Pr(\lambda_0 \cdot (uv) = 0) \le 3/4$, i.e.,
\begin{equation}\label{eq:j-gap}
j > 0 \implies j \ge \log(4/3).
\end{equation}

Applying Lemma~\ref{lem:slice-rank} to the trilinear form $(u, v, \lambda) \mapsto \lambda \cdot (uv)$ on $W \times W \times A^\perp$ in Eq.~\eqref{eq:char-sum}, we can write it as a sum of $s = s_1 + s_2 + s_3 = \cO(j)$ slice terms:
\begin{equation}\label{eq:slice-decomp}
\lambda \cdot (uv) = \sum_{i=1}^{s_1} \alpha_i(u) B_i^{(1)}(v, \lambda) + \sum_{i=1}^{s_2} \beta_i(v) B_i^{(2)}(u, \lambda) + \sum_{i=1}^{s_3} \gamma_i(\lambda) B_i^{(3)}(u, v),
\end{equation}
where $\alpha_i, \beta_i : W \to \F_2$ and $\gamma_i : A^\perp \to \F_2$ are linear forms, and $B_i^{(1)}, B_i^{(2)}, B_i^{(3)}$ are bilinear forms.

To make every term in Eq.~\eqref{eq:slice-decomp} vanish simultaneously, define the subspaces where these linear factors are zero:
\begin{align}
W_1 &:= \bigl\{w \in W : \alpha_i(w) = 0 \text{ for all } i \le s_1,\ \beta_i(w) = 0 \text{ for all } i \le s_2\bigr\}, \\
\Lambda &:= \bigl\{\lambda \in A^\perp : \gamma_i(\lambda) = 0 \text{ for all } i \le s_3\bigr\}.
\end{align}
Imposing $s_1 + s_2$ linear equations on $W$ and $s_3$ linear equations on $A^\perp$ lowers their dimensions by at most $s_1 + s_2$ and $s_3$, respectively:
\begin{equation}\label{eq:w1-lambda-codim}
\dim W - \dim W_1 \le s_1 + s_2, \qquad \dim A^\perp - \dim \Lambda \le s_3.
\end{equation}
For any $u, v \in W_1$ and $\lambda \in \Lambda$, we have $\alpha_i(u) = \beta_i(v) = \gamma_i(\lambda) = 0$ for all $i$, so Eq.~\eqref{eq:slice-decomp} gives $\lambda \cdot (uv) = 0$. Hence every product $uv$ ($u, v \in W_1$) is orthogonal to $\Lambda$, and by linearity $W_1^2 \subseteq \Lambda^\perp$.

Finally, because $\Lambda \subseteq A^\perp$, any vector orthogonal to $A^\perp$ is also orthogonal to $\Lambda$, so $A = (A^\perp)^\perp \subseteq \Lambda^\perp$. Comparing dimensions in $\F_2^{2k}$ via Eq.~\eqref{eq:w1-lambda-codim} gives
\begin{equation}
\dim \Lambda^\perp - \dim A = (2k - \dim \Lambda) - (2k - \dim A^\perp) = \dim A^\perp - \dim \Lambda \le s_3.
\end{equation}
Extending a basis of $A$ to a basis of $\Lambda^\perp$ by adding at most $s_3$ vectors (whose span we denote by $F \subseteq \F_2^{2k}$) yields
\begin{equation}
W_1^2 \subseteq \Lambda^\perp = A + F, \quad \dim W - \dim W_1 \le s_1 + s_2, \quad \dim F \le s_3,
\end{equation}
with $s_1 + s_2 + s_3 = s = \cO(j)$. Thus $W_1^2$ lies inside the self-orthogonal subspace $A$ up to a low-dimensional error subspace $F$.

Next, we shrink $W_1$ to eliminate any remaining non-orthogonality inside $W_1^2$. For any subspace $U \subseteq W_1$, set $R(U) := U^2 \cap (U^2)^\perp$ and measure its non-orthogonality by $d(U) := \dim(U^2) - \dim R(U)$, so $d(U) = 0$ if and only if $U^2 \perp U^2$. Initially, every vector in $A \cap F^\perp$ is orthogonal to both $A$ (as $A \perp A$) and $F$, hence to $A + F \supseteq W_1^2$. Thus, $A \cap F^\perp\subseteq (W_1^2)^{\perp}$ and $W_1^2 \cap (A \cap F^\perp) \subseteq R(W_1)$. Since $\dim(A + F) - \dim A \le \dim F$ and orthogonality to $F$ imposes at most $\dim F$ linear equations on $A$, which implies $\dim A - \dim (A\cap F^\perp)\leq \dim F$, the subspace $A \cap F^\perp$ has codimension at most $2\dim F$ in $A + F$, which gives
\begin{equation}
d(W_1) = \dim(W_1^2) - \dim R(W_1) \le \dim(W_1^2) - \dim\bigl(W_1^2 \cap (A \cap F^\perp)\bigr) \leq \dim(A+F) - \dim(A\cap F^\perp) \leq 2\dim F.
\end{equation}

We reduce $d(U)$ to $0$ iteratively starting from $U = W_1$. While $d(U) > 0$, we have $U^2 \ne R(U)$, so there exists $u \in U$ such that $uU := \{uv : v \in U\}$ is not contained in $R(U)$. Define $U' := \{v \in U : uv \in R(U)\}$ with $uU' = uU\cap R(U)$ and let $t_0 := \dim U - \dim U' = \dim(uU) - \dim(uU \cap R(U)) \ge 1$. Because $uU \subseteq U^2$, we have $\bigl(U^2 + (uU)^\perp\bigr)^\perp = (U^2)^\perp \cap (uU) = uU \cap R(U)$, and therefore $\dim\bigl(U^2 + (uU)^\perp\bigr) = 2k - \dim(uU \cap R(U))$. Applying the dimension formula to $U^2$ and $(uU)^\perp$ directly gives
\begin{equation}
\dim\bigl(U^2 \cap (uU)^\perp\bigr) = \dim(U^2) + \bigl(2k - \dim(uU)\bigr) - \bigl(2k - \dim(uU \cap R(U))\bigr) = \dim(U^2) - t_0.
\end{equation}

Next, we check that both $(U')^2$ and $R(U)$ lie inside $U^2 \cap (uU)^\perp$:
\begin{itemize}
\item For any $v, v' \in U'$ and $z \in U$, coordinatewise multiplication gives $(vv')\cdot(uz) = (uv)\cdot(v'z) = 0$ (since $uv \in R(U) \subseteq (U^2)^\perp$ and $v'z \in U^2$), so $(U')^2 \subseteq U^2 \cap (uU)^\perp$.
\item Since $uU \subseteq U^2$, we have $(U^2)^\perp \subseteq (uU)^\perp$, so $R(U) = U^2 \cap (U^2)^\perp \subseteq U^2 \cap (uU)^\perp$.
\end{itemize}
Hence $(U')^2 + R(U) \subseteq U^2 \cap (uU)^\perp$, which yields $\dim\bigl((U')^2 + R(U)\bigr) \le \dim(U^2) - t_0$. Finally, since $(U')^2 \subseteq U^2$ implies $(U^2)^\perp \subseteq ((U')^2)^\perp$, we have $(U')^2 \cap R(U) = (U')^2 \cap (U^2)^\perp \subseteq R(U')$. Putting these together gives
\begin{align}
d(U') &= \dim\bigl((U')^2\bigr) - \dim R(U') \nonumber\\
&\le \dim\bigl((U')^2\bigr) - \dim\bigl((U')^2 \cap R(U)\bigr) \nonumber\\
&= \dim\bigl((U')^2 + R(U)\bigr) - \dim R(U) \le \bigl(\dim(U^2) - t_0\bigr) - \dim R(U) = d(U) - t_0.
\end{align}
Each iteration lowers $\dim U$ by $t_0$ and lowers $d(U)$ by at least $t_0$, so terminating at $d(W_2) = 0$ loses at most $d(W_1) \le 2\dim F$ dimensions. This yields $W_2 \subseteq W_1$ satisfying $W_2^2 \perp W_2^2$ and $\dim W - \dim W_2 \le (\dim W - \dim W_1) + 2\dim F = \cO(j)$.

\emph{Part 2: Enforcing $\wt|_{S^2} \equiv 0 \pmod 4$ (losing at most $3g$ dimensions).}
Because $W_2 \subseteq W$ is a subspace, if $(a, b) \in W \times W$ and $(u, v) \in W_2 \times W_2$ are drawn independently and uniformly, then $(a+u, b+v)$ is still uniformly distributed on $W \times W$. By the triangle inequality,
\begin{equation}
2^{-g} = |\gamma(W)| = \left|\mathbb{E}_{a, b \in W}\,\mathbb{E}_{u, v \in W_2}\bigl[(-1)^{\wt((a+u)(b+v))/2}\bigr]\right| \le \mathbb{E}_{a, b \in W}\left|\mathbb{E}_{u, v \in W_2}\bigl[(-1)^{\wt((a+u)(b+v))/2}\bigr]\right|.
\end{equation}
Hence there exists a fixed pair $(a, b) \in W \times W$ such that
\begin{equation}\label{eq:coset-bias}
\left|\mathbb{E}_{u, v \in W_2}\bigl[(-1)^{Q(u, v)}\bigr]\right| \ge 2^{-g}, \quad Q(u, v) := \frac{1}{2}\wt\bigl((a+u)(b+v)\bigr) \bmod 2,
\end{equation}
where $\wt((a+u)(b+v))$ is even because $a+u, b+v \in W \subseteq T = T^\perp$.

Define two forms on $W_2 \times W_2$:
\begin{equation}
B_0(u, v) := \frac{1}{2}\wt(uv) \bmod 2, \quad D_s(u, v) := s \cdot (uv) \quad (s \in \F_2^{2k}).
\end{equation}
Clearly $D_s$ is bilinear and symmetric. For $B_0$, applying Eqs.~\eqref{eq:weight-sum} and~\eqref{eq:weight-product} to any $u_1, u_2, v \in W_2$ gives $\wt((u_1+u_2)v) \equiv \wt(u_1 v) + \wt(u_2 v) + 2((u_1 v)\cdot(u_2 v)) \pmod 4$. Since $W_2^2 \perp W_2^2$, the cross term vanishes, so $B_0$ is also bilinear and symmetric. Moreover, $B_0(u, u) = \frac{1}{2}\wt(u) \equiv 0 \pmod 2$ for every $u \in W_2 \subseteq T$ (as $\wt|_T \equiv 0 \pmod 4$), so $B_0$ is alternating.

To expand $Q(u, v)$, write $(a+u)(b+v) = ab + av + bu + uv$. Applying Eq.~\eqref{eq:weight-sum} repeatedly modulo $4$ to the sum of these four vectors (each having even signed weight) and dividing by $2$ yields
\begin{align}
Q(u, v) &\equiv \frac{1}{2}\wt(ab) + \frac{1}{2}\wt(av) + \frac{1}{2}\wt(bu) + \frac{1}{2}\wt(uv) \nonumber\\
&\quad + (ab)\cdot(av) + (ab)\cdot(bu) + (ab)\cdot(uv) + (av)\cdot(bu) + (av)\cdot(uv) + (bu)\cdot(uv) \pmod 2.
\end{align}
Using $z^2 = z$ over $\F_2$ to simplify the six cross terms, we have $(ab)\cdot(uv) = (av)\cdot(bu)$ (so they cancel modulo $2$), $(ab)\cdot(av) = (ab)\cdot v$, $(ab)\cdot(bu) = (ab)\cdot u$, $(av)\cdot(uv) = D_a(u, v)$, and $(bu)\cdot(uv) = D_b(u, v)$. Collecting terms gives
\begin{equation}\label{eq:Q-expand}
Q(u, v) \equiv \frac{1}{2}\wt(bu) + \frac{1}{2}\wt(av) + \bigl(B_0 + D_a + D_b\bigr)(u, v) + \ell(u, v) \pmod 2,
\end{equation}
where $\ell(u, v) := \frac{1}{2}\wt(ab) + (ab)\cdot u + (ab)\cdot v$ is affine in $(u, v)$.

Next, write $x = (u, v) \in W_2 \oplus W_2$, square Eq.~\eqref{eq:coset-bias}, and substitute $x' = x + y$:
\begin{equation}\label{eq:Q-square}
2^{-2g} \le \mathbb{E}_{x, x' \in W_2 \oplus W_2}\bigl[(-1)^{Q(x) + Q(x')}\bigr] = \mathbb{E}_{y \in W_2 \oplus W_2}\Bigl[(-1)^{Q(y)+Q(0)}\,\mathbb{E}_{x \in W_2 \oplus W_2}\bigl[(-1)^{P_Q(x, y)}\bigr]\Bigr],
\end{equation}
where $P_Q(x, y) := Q(x+y) + Q(x) + Q(y) + Q(0) \bmod 2$ is the polar form of $Q$. We evaluate $P_Q(x, y)$ for $x = (u_1, v_1)$ and $y = (u_2, v_2)$ by applying the operation $f \mapsto f(x+y) + f(x) + f(y) + f(0)$ to each term of Eq.~\eqref{eq:Q-expand}:
\begin{itemize}
\item The affine term $\ell(u, v)$ contributes $0$.
\item Any bilinear term $F(u, v)$ contributes $F(u_1 + u_2, v_1 + v_2) + F(u_1, v_1) + F(u_2, v_2) = F(u_1, v_2) + F(u_2, v_1)$, which for the symmetric form $F = B_0 + D_a + D_b$ equals $(B_0 + D_a + D_b)(u_1, v_2) + (B_0 + D_a + D_b)(v_1, u_2)$.
\item The term $\frac{1}{2}\wt(bu)$ contributes $\frac{1}{2}\wt(b(u_1+u_2)) + \frac{1}{2}\wt(bu_1) + \frac{1}{2}\wt(bu_2) \equiv (bu_1)\cdot(bu_2) = D_b(u_1, u_2) \pmod 2$ by Eq.~\eqref{eq:weight-sum}. Similarly, $\frac{1}{2}\wt(av)$ contributes $D_a(v_1, v_2)$.
\end{itemize}
Summing these contributions shows that $P_Q$ is a bilinear form on $W_2 \oplus W_2$:
\begin{equation}
P_Q\bigl((u_1, v_1), (u_2, v_2)\bigr) = D_b(u_1, u_2) + (B_0 + D_a + D_b)(u_1, v_2) + (B_0 + D_a + D_b)(v_1, u_2) + D_a(v_1, v_2).
\end{equation}
Fixing a basis of $W_2$ and identifying each bilinear form on $W_2$ with its matrix over $\F_2$ (and vectors with their coordinate columns), $P_Q$ has the block matrix
\begin{equation}\label{eq:PQ-matrix}
P_Q\bigl((u_1, v_1), (u_2, v_2)\bigr) = \begin{pmatrix} u_1^\top & v_1^\top \end{pmatrix} \begin{pmatrix} D_b & B_0 + D_a + D_b \\ B_0 + D_a + D_b & D_a \end{pmatrix} \begin{pmatrix} u_2 \\ v_2 \end{pmatrix}.
\end{equation}

Because $x \mapsto P_Q(x, y)$ is linear for each fixed $y$, the inner expectation in Eq.~\eqref{eq:Q-square} equals $1$ if $y \in \ker P_Q := \{y : P_Q(x, y) = 0 \ \forall x\}$ and $0$ otherwise. Eq.~\eqref{eq:Q-square} therefore simplifies to
\begin{equation}
2^{-2g} \le \Pr_{y \in W_2 \oplus W_2}(y \in \ker P_Q) = \frac{|\ker P_Q|}{|W_2 \oplus W_2|} = 2^{-\operatorname{rank} P_Q},
\end{equation}
giving $\operatorname{rank} P_Q \le 2g$. Since the rank of any submatrix of Eq.~\eqref{eq:PQ-matrix} is at most $\operatorname{rank} P_Q$, each block $D_a$, $D_b$, and $B_0 + D_a + D_b$ has rank at most $2g$. Over $\F_2$, writing $B_0 = (B_0 + D_a + D_b) + D_a + D_b$ and using subadditivity of rank yields
\begin{equation}
\operatorname{rank} B_0 \le \operatorname{rank}(B_0 + D_a + D_b) + \operatorname{rank} D_a + \operatorname{rank} D_b \le 6g.
\end{equation}

Because $B_0$ is an alternating bilinear form on $W_2$, it has even rank $2m := \operatorname{rank} B_0 \le 6g$ and admits a symplectic decomposition $W_2 = \ker B_0 \oplus \Span\{e_1, f_1, \dots, e_m, f_m\}$ with $B_0(e_i, f_j) = \delta_{ij}$ and $B_0(e_i, e_j) = B_0(f_i, f_j) = 0$. Setting $S := \ker B_0 \oplus \Span\{e_1,\dots,e_m\} \subseteq W_2$ yields $\dim W_2 - \dim S = m \le 3g$ and $B_0(u, v) = 0$, i.e., $\wt(uv) \equiv 0 \pmod 4$, for all $u, v \in S$. Since $S^2 \subseteq W_2^2$ is self-orthogonal, Eq.~\eqref{eq:weight-sum} extends this from products $uv$ to all linear combinations $z \in S^2$, giving $\wt|_{S^2} \equiv 0 \pmod 4$. Applying Lemma~\ref{lem:rigidity} to $S \subseteq T$ yields $\dim S \le u_0$, and hence
\begin{equation}
\dim W - u_0 \le \dim W - \dim S = (\dim W - \dim W_2) + (\dim W_2 - \dim S) \le \cO(j) + 3g \le C_1(j + g),
\end{equation}
proving Eq.~\eqref{eq:codim-jg}.

Now we bound $|\beta(W)|$.
For any fixed subspace $A_0 \subseteq \F_2^{2k}$ and any fixed $t, u \in W$, the set $\{v \in W : t + uv \in A_0\}$ is either empty or a coset of the subspace $\{v \in W : uv \in A_0\}$, so it has size at most $|\{v \in W : uv \in A_0\}|$. Averaging over uniform $t, u, v \in W$ gives
\begin{equation}\label{eq:target-hit}
\Pr(h_i \in A_0) = \Pr_{t, u, v \in W}(t + uv \in A_0) \le \Pr_{u, v \in W}(uv \in A_0) = 2^{-j(A_0)}.
\end{equation}
Since $A = \Span\{h_1,\dots,h_r\} \subseteq \F_2^{2k}$ has $\dim A \le 2k$, whenever $r \ge 2k$ there exists an index subset $I \subseteq \{1,\dots,r\}$ of size $2k$ such that $A = A_I := \Span\{h_i : i \in I\}$, forcing all remaining $r - 2k$ vectors $h_i$ ($i \notin I$) to fall in $A_I$. For any $J > 0$, set $J_* := \max\{J, \log(4/3)\}$; by Eq.~\eqref{eq:j-gap}, $j(A_I) \ge J$ implies $j(A_I) \ge J_*$. Conditioning on $\{h_i : i \in I\}$ and applying Eq.~\eqref{eq:target-hit} independently to the remaining $r - 2k$ targets, a union bound over $I$ yields
\begin{equation}\label{eq:j-tail}
\Pr\bigl(j(A) \ge J\bigr) \le \sum_{\substack{I \subseteq \{1,\dots,r\}\\ |I| = 2k}} \Pr\bigl(j(A_I) \ge J_* \text{ and } h_i \in A_I\ \forall i \notin I\bigr) \le \binom{r}{2k} 2^{-(r - 2k) J_*} \le 2^{-r J_*/2} \le 2^{-r J/2}.
\end{equation}
The last inequality follows immediately from $J_* = \max\{J, \log(4/3)\} \ge J$. To verify the third inequality, rewrite it as $\binom{r}{2k} \le 2^{(r/2 - 2k) J_*}$, or equivalently $\log\binom{r}{2k} \le (r/2 - 2k) J_*$. Using $\binom{r}{2k} \le (er/(2k))^{2k}$ and $J_* \ge \log(4/3)$, it suffices to check
\begin{equation}
\log\binom{r}{2k} \le 2k\log\!\left(\frac{er}{2k}\right) \le \left(\frac{r}{2} - 2k\right)\log(4/3) \le \left(\frac{r}{2} - 2k\right) J_*.
\end{equation}
Dividing the middle inequality by $2k$ gives $\log(er/(2k)) \le (r/(4k) - 1)\log(4/3)$. Since the left-hand side grows logarithmically in $r/k$ while the right-hand side grows linearly, this holds for all $r \ge 70k$, which is guaranteed whenever $\ell \ge Lk$ with $L \ge 350$ (as $r = \lfloor \ell/5 \rfloor$).

Finally, set $x_W := (\dim W - u_0)_+$. The cases $x_W = 0$ (as $|\beta(W)| \le 1$) and $\gamma(W) = 0$ (as $\beta(W) = 0$) are trivial, so assume $x_W > 0$ and $\gamma(W) \ne 0$, and put $J := x_W/(2C_1)$.
\begin{itemize}
\item If $g \ge J$, then Eq.~\eqref{eq:beta-factor} gives $|\beta(W)| \le |\gamma(W)|^r = 2^{-rg} \le 2^{-rJ}$.
\item If $g < J$, then Eq.~\eqref{eq:codim-jg} shows that $A \perp A$ implies $j(A) \ge x_W/C_1 - g = 2J - g > J$, so Eqs.~\eqref{eq:beta-factor} and~\eqref{eq:j-tail} give $|\beta(W)| \le \Pr(A \perp A) \le \Pr(j(A) \ge J) \le 2^{-rJ/2}$.
\end{itemize}
In both cases, $|\beta(W)| \le 2^{-r x_W/(4C_1)}$. Since $r = \lfloor \ell/5 \rfloor = \Theta(\ell)$, choosing an absolute constant $c \in (0, 1/2]$ with $c\ell \le r/(4C_1)$ yields $|\beta(W)| \le d_\ell^{-c x_W}$.
\end{proof}

\subsubsection{Step 3: Inverting the mixture to prove Lemma~\ref{lem:diagonal}}
\begin{proof}[Proof of Lemma~\ref{lem:diagonal}]
Fix $u_0 \in \{k - \delta(\overline{T})/7,\, k - m_T\}$, the target bound is $|w(V)| \le d_\ell^{-B(\dim V - u_0)_+}$. Partitioning the i.i.d. uniform tuples $Z \in V^\ell$ in Eq.~\eqref{eq:beta-def} by their span $W = V(Z) \subseteq V$ gives
\begin{equation}\label{eq:mixture-invert}
\beta(V) = p(V)\, w_1(V) + \sum_{W \subsetneq V} q_V(W)\, w_1(W),
\end{equation}
where $q_V(W) := \Pr_{Z \sim V^\ell}(V(Z) = W)$ and $p(V) := q_V(V)$. Let $v := \dim V \le k$. We first bound the probabilities $q_V(W)$ and $p(V)$ directly:
\begin{itemize}
\item \emph{Probability of landing in a fixed proper subspace $W \subsetneq V$.} Write $h := v - \dim W \ge 1$. Because $z_1, \dots, z_\ell$ are i.i.d.\ uniform in $V$, each row lies in $W$ with probability $|W|/|V| = 2^{\dim W}/2^v = 2^{-h}$, so
\begin{equation}
q_V(W) = \Pr\bigl(V(Z) = W\bigr) \le \Pr\bigl(z_1, \dots, z_\ell \in W\bigr) = \bigl(2^{-h}\bigr)^\ell = d_\ell^{-h}.
\end{equation}
\item \emph{Number of subspaces of dimension $v - h$.} Identifying $V$ with $\F_2^v$ in a fixed basis, every subspace $W \subsetneq V$ of dimension $v - h$ is the solution space of $h$ linear equations $a_1 \cdot x = \cdots = a_h \cdot x = 0$ with $a_1, \dots, a_h \in \F_2^v$. Since there are $2^v$ choices for each $a_i$, there are at most $(2^v)^h = 2^{vh} \le 2^{kh}$ such subspaces. In particular, for $h = 1$, each $(v - 1)$-dimensional subspace $H \subsetneq V$ is defined by a single nonzero vector $a \in \F_2^v \setminus \{0\}$, so there are $2^v - 1 < 2^k$ such subspaces.
\item \emph{Lower bound on $p(V)$.} The event $V(Z) \ne V$ means that $V(Z)$ is contained in some $(v - 1)$-dimensional subspace $H \subsetneq V$. Taking a union bound over all $2^v - 1$ such subspaces gives
\begin{equation}
1 - p(V) = \Pr\bigl(V(Z) \ne V\bigr) \le \sum_{\substack{H \subsetneq V \\ \dim H = v - 1}} \Pr\bigl(z_1, \dots, z_\ell \in H\bigr) = (2^v - 1) d_\ell^{-1} < 2^k d_\ell^{-1},
\end{equation}
and hence $p(V) \ge 1 - 2^k d_\ell^{-1} \ge 1/2$ for all $\ell \ge k + 1$.
\end{itemize}

Now write $M_V := p(V) w_1(V)$ and $x := (\dim V - u_0)_+$, with $c \in (0, 1/2]$ from Lemma~\ref{lem:beta}. We prove $|M_V| \le 2 d_\ell^{-cx}$ by induction on $\dim V$. For the base case $\dim V = 0$, note that $u_0 \ge 0$ (since $m_T \le k/2$ and $\delta(\overline{T}) \le k$), so $x = 0$ and $|M_{\{0\}}| = |\beta(\{0\})| \le 1 \le 2 d_\ell^{-cx}$.

For $\dim V \ge 1$, every proper subspace $W \subsetneq V$ with $h := \dim V - \dim W \ge 1$ satisfies $(\dim W - u_0)_+ = (x - h)_+$, so the induction hypothesis and $p(W) \ge 1/2$ give $|w_1(W)| = |M_W|/p(W) \le 4 d_\ell^{-c(x-h)_+}$. Because $(x - h)_+ \ge x - h$, we have $h + c(x - h)_+ \ge cx + (1 - c)h$. Substituting these bounds together with Lemma~\ref{lem:beta} into Eq.~\eqref{eq:mixture-invert} yields
\begin{align}
|M_V| &\le |\beta(V)| + \sum_{W \subsetneq V} q_V(W)\,|w_1(W)| \nonumber\\
&\le d_\ell^{-cx} + 4 \sum_{h=1}^{v} 2^{kh} d_\ell^{-h - c(x-h)_+} \nonumber\\
&\le d_\ell^{-cx}\!\left(1 + 4\sum_{h=1}^{\infty} \bigl(2^k d_\ell^{-(1-c)}\bigr)^h\right).
\end{align}
Since $c \le 1/2$ and $\ell \ge Lk$, we have $2^k d_\ell^{-(1-c)} \le 2^{k - \ell/2} \le 1/8$ once $L \ge 8$, so the geometric series is at most $4 \sum_{h=1}^{\infty} 8^{-h} = 4/7 < 1$. Hence $|M_V| \le 2 d_\ell^{-cx}$, completing the induction.

Dividing by $p(V) \ge 1/2$ gives $|w_1(V)| \le 4 d_\ell^{-cx}$. If $x = 0$, then $|w_1(V)| \le 1 = d_\ell^{-cx/2}$ holds trivially. If $x > 0$, then because $\dim V$, $m_T$, and $\delta(\overline{T})$ are integers, $x = \dim V - u_0$ is at least $1/7$; enlarging $L$ so that $c\ell/14 \ge 2$ gives $4 d_\ell^{-cx/2} \le 4 \cdot 2^{-c\ell/14} \le 1$, and therefore $|w_1(V)| \le d_\ell^{-cx/2}$. Finally, taking $R_{\mathrm{rnd}} = \lceil 2B/c \rceil$ independent rounds yields $|w(V)| = |w_1(V)|^{R_{\mathrm{rnd}}} \le d_\ell^{-Bx}$, completing the proof.
\end{proof}

\subsection{Combining the layers to prove Proposition~\ref{prop:local}}\label{sec:combine-layers}
With Lemma~\ref{lem:diagonal} in hand, we return to the target operator norm in Eq.~\eqref{eq:target-local}. Throughout this subsection, $T$ remains the fixed input commutant element, while $U \in \Sigma_{k,k}$ indexes the Clifford projection. Set $X := (\Phi_D^{(k)} \circ \mathcal{H}_\ell \circ \Phi_D^{(k)})(R(T))$, so that $f_\ell(T) = \|\Phi_C^{(k)}(X)\|_\infty$. We bound $\|\Phi_C^{(k)}(X)\|_\infty$ in three steps: Step~1 reduces the operator norm to bounding the sum of $|\alpha_U|$ at a fixed defect subspace, Step~2 computes and bounds each matrix entry $|X[Z]|$, and Step~3 substitutes this bound into $|\alpha_U|$ and evaluates the sum at a fixed defect using a fixed reference subspace $U_0$.

\subsubsection{Step 1: Reducing to a sum at a fixed defect}

Since $\Phi_C^{(k)}$ is the orthogonal projection (under the Hilbert--Schmidt inner product) onto $\Span\{R(U) : U \in \Sigma_{k,k}\}$, any operator $\widetilde{X}$ satisfying $\Tr(R(U')^\dagger \widetilde{X}) = \Tr(R(U')^\dagger X)$ for every $U' \in \Sigma_{k,k}$ has the exact same Clifford average $\Phi_C^{(k)}(\widetilde{X}) = \Phi_C^{(k)}(X)$. Rather than inverting the non-orthogonal basis $\{R(U)\}$, we construct a simpler operator $\widetilde{X}$ with the same overlaps as $X$ whose operator norm is easy to bound.

For each $U \in \Sigma_{k,k}$, let $E_U$ be the $0$-$1$ matrix whose entries are $E_U[Z] = \mathbf{1}\{V(Z) = U\}$ (i.e., the $\ell$ binary rows of $Z$ span \emph{exactly} $U$), and define
\begin{equation}
F_U := d_\ell^{-m_U} E_U, \quad \alpha_U := d_\ell^{m_U - k} \sum_{Z \in U^\ell} X[Z].
\end{equation}
We verify two properties of $E_U$ and $F_U$:
\begin{itemize}
\item \emph{Norm bound $\|F_U\|_\infty \le 1$.} Since $0 \le E_U[Z] \le R(U)[Z]$ for every entry $Z$, $\|E_U\|_\infty \le \|R(U)\|_\infty = d_\ell^{m_U}$, so $\|F_U\|_\infty = d_\ell^{-m_U}\|E_U\|_\infty \le 1$.
\item \emph{Exact orthogonality to $R(U')$.} Let $p_* = \prod_{j=0}^{k-1}(1 - 2^{j-\ell}) \ge 1 - \sum_{j=0}^{k-1} 2^{j-\ell} \ge 1/2$ (for $\ell \ge k+1$) be the probability that $\ell$ i.i.d.\ uniform rows in a $k$-dimensional space span the whole space. Out of the $|U|^\ell = d_\ell^k$ entries in $U^\ell$, exactly $p_* d_\ell^k$ have $V(Z) = U$. Moreover, if $U' \ne U$, no tuple spanning $U$ can lie in $(U')^\ell$ (since $\dim U = \dim U' = k$, $U \subseteq U'$ implies $U = U'$). Thus $\Tr(R(U')^\dagger E_U) = \delta_{U, U'}\, p_* d_\ell^k$.
\end{itemize}
Setting $\widetilde{X} := p_*^{-1} \sum_{U \in \Sigma_{k,k}} \alpha_U F_U$, we immediately obtain, for every $U' \in \Sigma_{k,k}$,
\begin{equation}
\Tr\!\bigl(R(U')^\dagger \widetilde{X}\bigr) = p_*^{-1} \alpha_{U'} d_\ell^{-m_{U'}} \Tr\!\bigl(R(U')^\dagger E_{U'}\bigr) = \sum_{Z \in (U')^\ell} X[Z] = \Tr\!\bigl(R(U')^\dagger X\bigr),
\end{equation}
and hence $\Phi_C^{(k)}(X) = \Phi_C^{(k)}(\widetilde{X})$. Because $\Phi_C^{(k)}$ is an average of unitary conjugations (each preserving $\|\cdot\|_\infty$), the triangle inequality gives
\begin{equation}
f_\ell(T) = \|\Phi_C^{(k)}(\widetilde{X})\|_\infty \le \|\widetilde{X}\|_\infty = p_*^{-1} \left\|\sum_{U \in \Sigma_{k,k}} \alpha_U F_U\right\|_\infty.
\end{equation}

Next, we organize the sum by the ket and bra row spans. For any entry $Z = (u_i, v_i)_{i=1}^\ell$ in $E_U$, its full rows span $U$, so its ket rows $\{u_i\}$ span the ket projection $\pi_{\mathrm{ket}}(U) = \{u \in \F_2^k : \exists v,\ (u, v) \in U\}$. Since $U = U^\perp$, a vector $w \in \F_2^k$ is orthogonal to $\pi_{\mathrm{ket}}(U)$ if and only if $(w, 0) \in U^\perp = U$, i.e., $w \in N_L(U)$. Therefore $\pi_{\mathrm{ket}}(U) = N_L(U)^\perp$. By the same argument, the bra rows $\{v_i\}$ span $N_R(U)^\perp$.

For each subspace $N \subseteq \F_2^k$, let $\Pi_N$ be the projector onto computational-basis tuples whose $\ell$ rows span \emph{exactly} $N^\perp$. Distinct subspaces $N$ give disjoint sets of tuples, so the projectors $\{\Pi_N\}$ are mutually orthogonal ($\sum_N \Pi_N \le I$), and every $F_U$ satisfies $F_U = \Pi_{N_L(U)} F_U \Pi_{N_R(U)}$. For any unit vectors $v, w$, using $\|F_U\|_\infty \le 1$, splitting $|\alpha_U| = |\alpha_U|^{1/2} |\alpha_U|^{1/2}$, and applying Cauchy--Schwarz yields
\begin{align}
\left|\bra{v}\sum_U \alpha_U F_U \ket{w}\right|
&\le \sum_U |\alpha_U|\, \|\Pi_{N_L(U)} v\|\,\|F_U\|_\infty\,\|\Pi_{N_R(U)} w\| \nonumber\\
&\le \left(\sum_U |\alpha_U|\, \|\Pi_{N_L(U)} v\|^2\right)^{1/2} \left(\sum_U |\alpha_U|\, \|\Pi_{N_R(U)} w\|^2\right)^{1/2} \nonumber\\
&= \left(\sum_N \|\Pi_N v\|^2 \sum_{U:\, N_L(U)=N} |\alpha_U|\right)^{1/2} \left(\sum_N \|\Pi_N w\|^2 \sum_{U:\, N_R(U)=N} |\alpha_U|\right)^{1/2}.
\end{align}
Since $\sum_N \|\Pi_N v\|^2 \le \|v\|^2 = 1$ and $\sum_N \|\Pi_N w\|^2 \le \|w\|^2 = 1$, taking the maximum over $N$ gives
\begin{equation}\label{eq:defect-overlaps}
f_\ell(T) \le p_*^{-1} \left(\max_N \sum_{U:\, N_L(U)=N} |\alpha_U|\right)^{1/2} \left(\max_N \sum_{U:\, N_R(U)=N} |\alpha_U|\right)^{1/2}.
\end{equation}
It therefore suffices to bound $\sum_{U:\, N_L(U)=N} |\alpha_U|$ for an arbitrary fixed left defect $N$ (the right-defect sum is identical by ket--bra symmetry).

\subsubsection{Step 2: Entrywise bound on $X[Z]$}
From Step~1, we need to bound $\alpha_U = d_\ell^{m_U - k} \sum_{Z \in U^\ell} X[Z]$. We first compute and bound each matrix entry $X[Z]$ for an arbitrary tuple $Z = (z_1,\dots,z_\ell) \in (\F_2^{2k})^\ell$ by applying the three layers of $X = (\Phi_D^{(k)} \circ \mathcal{H}_\ell \circ \Phi_D^{(k)})(R(T))$ one by one:
\begin{enumerate}
\item \emph{Starting operator $R(T)$ and first diagonal layer $\Phi_D^{(k)}$.} By definition, $R(T)$ is the $0$-$1$ matrix with entries $R(T)[Z'] = \mathbf{1}\{Z' \in T^\ell\}$. The diagonal layer $\Phi_D^{(k)}$ acts entrywise, multiplying each entry $Z' = (z'_1,\dots,z'_\ell)$ by the phase multiplier $w(V(Z'))$ from Lemma~\ref{lem:diagonal}, where $V(Z') := \Span\{z'_1,\dots,z'_\ell\}$. Hence
\begin{equation}
\bigl(\Phi_D^{(k)}(R(T))\bigr)[Z'] = w\bigl(V(Z')\bigr)\,\mathbf{1}\{Z' \in T^\ell\}.
\end{equation}
\item \emph{Hadamard layer $\mathcal{H}_\ell$.} On each qubit $i \in \{1,\dots,\ell\}$, writing $z'_i = (u'_i, v'_i)$ and $z_i = (u_i, v_i)$, conjugating by $H^{\otimes k}$ gives
\begin{equation}
H^{\otimes k}\ketbra{u'_i}{v'_i}H^{\otimes k} = 2^{-k} \sum_{u_i, v_i \in \F_2^k} (-1)^{u_i \cdot u'_i + v_i \cdot v'_i} \ketbra{u_i}{v_i} = 2^{-k} \sum_{z_i \in \F_2^{2k}} (-1)^{z_i \cdot z'_i} \ketbra{u_i}{v_i}.
\end{equation}
Taking the product over all $\ell$ qubits introduces the factor $(2^{-k})^\ell = 2^{-k\ell} = |T|^{-\ell}$ (since $\dim T = k$), turning the sum over $Z' \in T^\ell$ into an expectation over i.i.d.\ uniform rows $z'_1,\dots,z'_\ell \in T$:
\begin{equation}
\bigl((\mathcal{H}_\ell \circ \Phi_D^{(k)})(R(T))\bigr)[Z] = 2^{-k\ell} \sum_{Z' \in T^\ell} w\bigl(V(Z')\bigr)\,(-1)^{\sum_{i=1}^\ell z_i \cdot z'_i} = \mathbb{E}_{z'_1,\dots,z'_\ell \in T}\Bigl[w\bigl(V(Z')\bigr)\,(-1)^{\sum_{i=1}^\ell z_i \cdot z'_i}\Bigr].
\end{equation}
\item \emph{Second diagonal layer $\Phi_D^{(k)}$.} Multiplying entry $Z$ by $w(V(Z))$ gives
\begin{equation}\label{eq:X-entry-exact}
X[Z] = w\bigl(V(Z)\bigr)\,\mathbb{E}_{z'_1,\dots,z'_\ell \in T}\Bigl[w\bigl(V(Z')\bigr)\,(-1)^{\sum_{i=1}^\ell z_i \cdot z'_i}\Bigr].
\end{equation}
\end{enumerate}

To bound Eq.~\eqref{eq:X-entry-exact}, denote the expectation on the right-hand side by
\begin{equation}\label{eq:EZ-def}
E(Z) := \mathbb{E}_{z'_1,\dots,z'_\ell \in T}\Bigl[w\bigl(V(Z')\bigr)\,(-1)^{\sum_{i=1}^\ell z_i \cdot z'_i}\Bigr].
\end{equation}
Our goal is to use the sign $(-1)^{\sum_{i=1}^\ell z_i \cdot z'_i}$ to show that $E(Z)$ receives contributions only when the rows of $Z$ are orthogonal to a subspace $W \subseteq T$ spanned by most of the rows of $Z'$. We do this in three elementary steps.

\emph{1. Reducing the sum $\sum_{i=1}^\ell z_i \cdot z'_i$ to at most $k$ nonzero terms.}
Because every vector $z'_i$ lies in the $k$-dimensional space $T$ while there are $\ell$ terms in $\sum_{i=1}^\ell z_i \cdot z'_i$, we can linearly recombine the $\ell$ rows so that at most $k$ terms remain in the exponent. Fix a basis $\{e_1,\dots,e_k\}$ of $T$, and define the $\ell \times k$ binary matrix $A$ with entries $A_{i,j} := z_i \cdot e_j$. Since $A$ has only $k$ columns, its rank satisfies $r_Z := \operatorname{rank}(A) \le k$. By Gaussian elimination on the rows of $A$, there exists an invertible $\ell \times \ell$ binary matrix $M$ such that the last $\ell - r_Z$ rows of $MA$ are all zero. Define new row tuples $\tilde{Z} = (\tilde{z}_1,\dots,\tilde{z}_\ell)$ and $\tilde{Z}' = (\tilde{z}'_1,\dots,\tilde{z}'_\ell)$ by
\begin{equation}
\tilde{z}_i := \sum_{m=1}^\ell M_{im} z_m, \quad \tilde{z}'_i := \sum_{n=1}^\ell (M^{-1})_{ni} z'_n \quad (i = 1,\dots,\ell).
\end{equation}
We check four direct consequences of this change of variables:
\begin{itemize}
\item Because $M^{-1}$ is invertible, the map $Z' \mapsto \tilde{Z}'$ is a bijection on $T^\ell$. Hence $\tilde{z}'_1,\dots,\tilde{z}'_\ell$ are still i.i.d.\ uniform in $T$, and they span the exact same subspace $V(\tilde{Z}') = V(Z')$.
\item The sum in the sign exponent is unchanged:
\begin{equation}
\sum_{i=1}^\ell \tilde{z}_i \cdot \tilde{z}'_i = \sum_{m, n=1}^\ell \left(\sum_{i=1}^\ell (M^{-1})_{ni} M_{im}\right) (z_m \cdot z'_n) = \sum_{m=1}^\ell z_m \cdot z'_m.
\end{equation}
\item For every $i > r_Z$ and every $j \in \{1,\dots,k\}$, $\tilde{z}_i \cdot e_j = \sum_{m=1}^\ell M_{im} (z_m \cdot e_j) = (MA)_{i,j} = 0$. Since $\{e_1,\dots,e_k\}$ is a basis of $T$, this implies $\tilde{z}_i \cdot u = 0$ for every $u \in T$. In particular, $\tilde{z}_i \cdot \tilde{z}'_i = 0$ for all $i > r_Z$.
\item Because $M$ is invertible, $\Span\{\tilde{z}_1,\dots,\tilde{z}_\ell\} = \Span\{z_1,\dots,z_\ell\} = V(Z)$, so for any subspace $W \subseteq T$, the condition $V(Z) \subseteq W^\perp$ is unchanged.
\end{itemize}
Relabeling $(\tilde{z}_i, \tilde{z}'_i)$ back to $(z_i, z'_i)$, Eq.~\eqref{eq:EZ-def} simplifies to
\begin{equation}\label{eq:EZ-reduced}
E(Z) = \mathbb{E}_{z'_{r_Z+1},\dots,z'_\ell \in T}\!\left[\mathbb{E}_{z'_1,\dots,z'_{r_Z} \in T}\Bigl[w\bigl(V(Z')\bigr)\,(-1)^{\sum_{i=1}^{r_Z} z_i \cdot z'_i}\Bigr]\right],
\end{equation}
where $z_i \cdot u = 0$ for all $u \in T$ and all $i > r_Z$. Notice that the last $\ell - r_Z$ rows $z'_{r_Z+1},\dots,z'_\ell$ no longer enter the sign $(-1)^{\sum_{i=1}^{r_Z} z_i \cdot z'_i}$ at all. They enter Eq.~\eqref{eq:EZ-reduced} only through $V(Z')$.

\emph{2. Cancellation when $V(Z) \not\subseteq W^\perp$.}
Fix any outcome of the last $\ell - r_Z$ rows $z'_{r_Z+1},\dots,z'_\ell \in T$, and denote their span by $W := \Span\{z'_{r_Z+1},\dots,z'_\ell\} \subseteq T$. We show that the inner expectation in Eq.~\eqref{eq:EZ-reduced} is zero unless $V(Z) \subseteq W^\perp$.

Suppose $V(Z) \not\subseteq W^\perp$, meaning some $z_{i_0}$ is not orthogonal to some $w_0 \in W$, i.e., $z_{i_0} \cdot w_0 = 1$. Because $z_i \cdot u = 0$ for all $i > r_Z$ and all $u \in T$ (and $W \subseteq T$), we must have $i_0 \le r_Z$. In the inner expectation over $(z'_1,\dots,z'_{r_Z}) \in T^{r_Z}$, replace $z'_{i_0}$ by $z'_{i_0} + w_0$ while keeping all other rows fixed. Since $w_0 \in W \subseteq T$, this simply permutes the tuples in $T^{r_Z}$, so the value of the inner expectation is unchanged. On the other hand:
\begin{itemize}
\item Because $w_0$ is already a linear combination of the fixed rows $z'_{r_Z+1},\dots,z'_\ell$, replacing $z'_{i_0}$ by $z'_{i_0} + w_0$ does not change the total span $V(Z') = \Span\{z'_1,\dots,z'_\ell\}$, and hence leaves $w(V(Z'))$ unchanged.
\item In the sum $\sum_{i=1}^{r_Z} z_i \cdot z'_i$, only the $i_0$-th term changes, from $z_{i_0} \cdot z'_{i_0}$ to $z_{i_0} \cdot (z'_{i_0} + w_0) = z_{i_0} \cdot z'_{i_0} + 1$, which multiplies $(-1)^{\sum_{i=1}^{r_Z} z_i \cdot z'_i}$ by $-1$.
\end{itemize}
Thus the inner expectation equals its own negative and must be $0$.

\emph{3. Bounding the surviving terms.}
Grouping the outer expectation in Eq.~\eqref{eq:EZ-reduced} according to the subspace $W = \Span\{z'_{r_Z+1},\dots,z'_\ell\} \subseteq T$ and discarding all $W$ with $V(Z) \not\subseteq W^\perp$, the triangle inequality gives
\begin{equation}\label{eq:EZ-split}
|E(Z)| \le \sum_{\substack{W \subseteq T\colon\\ V(Z) \subseteq W^\perp}} \Pr\bigl(\Span\{z'_{r_Z+1},\dots,z'_\ell\} = W\bigr) \cdot \max_{\substack{V' \subseteq T\colon\\ W \subseteq V'}} |w(V')|,
\end{equation}
because whenever $\Span\{z'_{r_Z+1},\dots,z'_\ell\} = W$, the full span $V(Z') = \Span\{z'_1,\dots,z'_\ell\}$ is a subspace of $T$ containing $W$.

For each subspace $W \subseteq T$ in Eq.~\eqref{eq:EZ-split}, write $q := k - \dim W$ and bound the two factors separately:
\begin{itemize}
\item \emph{Probability factor.} If $z'_{r_Z+1},\dots,z'_\ell$ span $W$, then in particular all $\ell - r_Z$ of these i.i.d.\ uniform rows from $T$ must lie in $W$. Each row lies in $W$ with probability $|W|/|T| = 2^{\dim W}/2^k = 2^{-q}$, so using $r_Z \le k$ and $d_\ell = 2^\ell$,
\begin{equation}
\Pr\bigl(\Span\{z'_{r_Z+1},\dots,z'_\ell\} = W\bigr) \le (2^{-q})^{\ell - r_Z} = 2^{r_Z q} 2^{-\ell q} \le 2^{kq} d_\ell^{-q}.
\end{equation}
\item \emph{Multiplier factor.} Every $V' \subseteq T$ with $W \subseteq V'$ satisfies $\dim V' \ge \dim W = k - q$, so $\dim V' - (k - \delta/7) \ge \delta/7 - q$. Applying Lemma~\ref{lem:diagonal}~\eqref{eq:phase-delta} (with $B = 7$) gives
\begin{equation}
|w(V')| \le d_\ell^{-7(\dim V' - (k - \delta/7))_+} \le d_\ell^{-7(\delta/7 - q)_+}.
\end{equation}
\end{itemize}
Multiplying the two bounds, each $W$ contributes at most $2^{kq} d_\ell^{-(q + 7(\delta/7 - q)_+)}$. Recall that $\delta \ge 1$ and set $\lambda = \lceil \delta/7 \rceil$. Checking all three integer cases for $q \in \{0,\dots,k\}$ verifies $q + 7(\delta/7 - q)_+ \ge \max\{q, \lambda\}$:
\begin{itemize}
\item $q = 0$: $0 + 7(\delta/7) = \delta \ge \lceil \delta/7 \rceil = \lambda = \max\{0, \lambda\}$;
\item $1 \le q < \delta/7$: $q + 7(\delta/7 - q) = \delta - 6q$ satisfies $\delta - 6q > 7q - 6q = q$ and $\delta - 6q > \delta - \frac{6}{7}\delta = \delta/7$. Since $\delta - 6q$ is an integer, $\delta - 6q \ge \max\{q, \lceil \delta/7 \rceil\} = \max\{q, \lambda\}$;
\item $q \ge \max\{1, \delta/7\}$: since $q$ is an integer with $q \ge \delta/7$, we have $q \ge \lambda$, so $q + 7(\delta/7 - q)_+ = q = \max\{q, \lambda\}$.
\end{itemize}
Substituting this into Eq.~\eqref{eq:EZ-split} and multiplying by $|w(V(Z))|$ from Eq.~\eqref{eq:X-entry-exact} yields
\begin{equation}\label{eq:X-entry-bound}
|X[Z]| \le \bigl|w\bigl(V(Z)\bigr)\bigr| \sum_{\substack{W \subseteq T\colon\\ V(Z) \subseteq W^\perp}} 2^{kq} d_\ell^{-\max\{q, \lambda\}}, \quad q = k - \dim W.
\end{equation}

\subsubsection{Step 3: Bounding $\sum_{U:\, N_L(U) = N} |\alpha_U|$}
Fix an arbitrary left defect subspace $N \subseteq \F_2^k$. By Step~1 (Eq.~\eqref{eq:defect-overlaps}), it suffices to bound $\sum_{U:\, N_L(U) = N} |\alpha_U|$. Every $U \in \Sigma_{k,k}$ with $N_L(U) = N$ has the same defect dimension $m_U = \dim N$. Set $p := k - \dim N$, so $m_U - k = -p$. Starting from $\alpha_U = d_\ell^{m_U - k} \sum_{Z \in U^\ell} X[Z]$ (Step~1) and substituting the entrywise bound Eq.~\eqref{eq:X-entry-bound} (Step~2), we obtain
\begin{equation}
|\alpha_U| \le d_\ell^{-p} \sum_{Z \in U^\ell} |X[Z]| \le d_\ell^{-p} \sum_{Z \in U^\ell} \bigl|w\bigl(V(Z)\bigr)\bigr| \sum_{\substack{W \subseteq T\colon\\ V(Z) \subseteq W^\perp}} 2^{kq} d_\ell^{-\max\{q, \lambda\}},
\end{equation}
where $q := k - \dim W$.

We now swap the sums over $Z$ and $W$. For a fixed subspace $W \subseteq T$, a tuple $Z = (z_1,\dots,z_\ell)$ satisfies both $Z \in U^\ell$ and $V(Z) = \Span\{z_1,\dots,z_\ell\} \subseteq W^\perp$ if and only if every row $z_i$ lies in both $U$ and $W^\perp$, i.e., $Z \in (U \cap W^\perp)^\ell$. Putting $W$ on the outside and pulling $2^{kq} d_\ell^{-\max\{q, \lambda\}}$ out of the inner sum over $Z$ gives
\begin{equation}\label{eq:alpha-split}
|\alpha_U| \le \sum_{W \subseteq T} 2^{kq} d_\ell^{-\max\{q, \lambda\}} \left(d_\ell^{-p} \sum_{Z \in (U \cap W^\perp)^\ell} \bigl|w\bigl(V(Z)\bigr)\bigr|\right).
\end{equation}

Fix $U$ and $W$, and set $a := \dim(U \cap W^\perp) \le \dim U = k$. Group the tuples $Z \in (U \cap W^\perp)^\ell$ according to their row span $V = V(Z) \subseteq U \cap W^\perp$ and its dimension $v := \dim V \in \{0,\dots,a\}$:
\begin{equation}
d_\ell^{-p} \sum_{Z \in (U \cap W^\perp)^\ell} \bigl|w\bigl(V(Z)\bigr)\bigr| = \sum_{v=0}^a \sum_{\substack{V \subseteq U \cap W^\perp\\ \dim V = v}} d_\ell^{-p}\, \bigl|\{Z : V(Z) = V\}\bigr|\, |w(V)|.
\end{equation}
For each fixed $v$-dimensional subspace $V \subseteq U \cap W^\perp$, every tuple $Z$ with $V(Z) = V$ lies in $V^\ell$, so there are at most $|V|^\ell = (2^v)^\ell = d_\ell^v$ such tuples:
\begin{itemize}
\item If $v \le p$, using $|w(V)| \le 1$ gives $d_\ell^{-p} \cdot d_\ell^v \cdot |w(V)| \le d_\ell^{v - p} = d_\ell^{-|v - p|}$.
\item If $v > p$, since $V \subseteq U$ and $p = k - m_U$, Lemma~\ref{lem:diagonal}~\eqref{eq:phase-defect} (with $B = 7$) gives $|w(V)| \le d_\ell^{-7(v - p)}$, so
\begin{equation}
d_\ell^{-p} \cdot d_\ell^v \cdot |w(V)| \le d_\ell^{v - p} \cdot d_\ell^{-7(v - p)} = d_\ell^{-6(v - p)} \le d_\ell^{-|v - p|}.
\end{equation}
\end{itemize}
In both cases, each $v$-dimensional subspace $V \subseteq U \cap W^\perp$ contributes at most $d_\ell^{-|v - p|}$. Because any $v$-dimensional subspace of the $a$-dimensional space $U \cap W^\perp$ is the solution space of $a - v$ linear equations on $U \cap W^\perp$, there are at most $(2^a)^{a-v} \le 2^{k(a-v)}$ such subspaces. Summing over $v$, factoring out $2^{k(a-p)}$, and using $p - v \le |v - p|$ together with $\ell \ge k + 2$ yields
\begin{align}\label{eq:sum-arrays}
d_\ell^{-p} \sum_{Z \in (U \cap W^\perp)^\ell} \bigl|w\bigl(V(Z)\bigr)\bigr|
&\le \sum_{v=0}^a 2^{k(a-v)} d_\ell^{-|v - p|} \nonumber\\
&= 2^{k(a-p)} \sum_{v=0}^a 2^{k(p-v) - \ell|v - p|} \nonumber\\
&\le 2^{k(a-p)} \sum_{v=0}^a 2^{-2|v - p|} \le 2 \cdot 2^{k(a-p)},
\end{align}
where the last inequality uses $\sum_{v=0}^a 2^{-2|v - p|} \le 1 + 2\bigl(4^{-1} + 4^{-2} + \cdots\bigr) = 1 + 2/3 < 2$. Substituting Eq.~\eqref{eq:sum-arrays} into Eq.~\eqref{eq:alpha-split} gives
\begin{equation}\label{eq:alpha-after-inner}
|\alpha_U| \le 2 \sum_{W \subseteq T} 2^{k(q + a - p)} d_\ell^{-\max\{q, \lambda\}}.
\end{equation}
We now upper bound the exponent $q + a - p$. First, because $W \subseteq T$ has dimension $k - q$, its dual $W^\perp$ contains $T^\perp = T$ and has dimension $2k - (k - q) = k + q$. Applying the dimension formula to $(U \cap W^\perp) \cap T = U \cap T$ inside $W^\perp$ gives $\dim(U \cap T) \ge a + k - (k + q) = a - q$, so
\begin{equation}\label{eq:a-upper}
a \le \dim(U \cap T) + q.
\end{equation}
Thus, $q+a-p\leq 2q + \dim(U \cap T) - p$.

To bound $\dim(U \cap T) - p$, choose a permutation $\pi \in S_k$ achieving $\delta(T, T_\pi) = \delta$ (so $\dim(T \cap T_\pi) = k - \delta$), and define the fixed subspace~\cite[Eq.~(4.21)]{Gross2021Clifford}
\begin{equation}
U_0 := (N \oplus 0) + \{(u, \pi u) : u \in N^\perp\} \in \Sigma_{k,k}.
\end{equation}
Both $N \oplus 0$ and $U \cap T \cap T_\pi$ are contained in $U \cap U_0$: $N \oplus 0 \subseteq U$ holds because $N = N_L(U)$, and for every $(u, \pi u) \in U \cap T \cap T_\pi$ and $w \in N$, we have $(w, 0) \in U = U^\perp$ and hence $u \cdot w = (u, \pi u) \cdot (w, 0) = 0$, giving $u \in N^\perp$ and $(u, \pi u) \in U_0$. Moreover, $(N \oplus 0) \cap (U \cap T \cap T_\pi) = \{0\}$ (since $(w, 0) = (u, \pi u)$ implies $\pi u = 0$, so $u = w = 0$). Since $\dim(N \oplus 0) = \dim N = k - p$, we have
\begin{equation}
\dim(U \cap U_0) \ge (k - p) + \dim(U \cap T \cap T_\pi).
\end{equation}
Because both $U \cap T$ and $T \cap T_\pi$ are subspaces of the $k$-dimensional space $T$, the dimension formula gives
\begin{equation}
\dim(U \cap T \cap T_\pi) \ge \dim(U \cap T) + \dim(T \cap T_\pi) - k = \dim(U \cap T) - \delta.
\end{equation}
Combining the last two inequalities and substituting $\delta(U, U_0) = k - \dim(U \cap U_0)$ yields $\dim(U \cap T) - p \le \delta - \delta(U, U_0)$. Together with Eq.~\eqref{eq:a-upper}, this gives
\begin{equation}\label{eq:a-minus-p}
q + a - p \le \dim(U \cap T) - p + 2q \le 2q + \delta - \delta(U, U_0).
\end{equation}

Substituting Eq.~\eqref{eq:a-minus-p} into Eq.~\eqref{eq:alpha-after-inner} and using $\delta \le 7\lambda$ together with $\ell\max\{q, \lambda\} = (\ell - 4k)\max\{q, \lambda\} + 4k\max\{q, \lambda\} \ge (\ell - 4k)\lambda + 4kq$ (for $\ell \ge 11k$), we obtain
\begin{align*}
|\alpha_U|
&\le 2 \sum_{W \subseteq T} 2^{k(2q + \delta - \delta(U, U_0)) - \ell\max\{q, \lambda\}} \\
&\le 2 \sum_{W \subseteq T} 2^{k(2q + 7\lambda - \delta(U, U_0)) - (\ell - 4k)\lambda - 4kq} \\
&= 2 \cdot 2^{-(\ell - 11k)\lambda}\, 2^{-k\delta(U, U_0)} \sum_{W \subseteq T} 2^{-2k(k - \dim W)}.
\end{align*}
Summing over all $U$ with $N_L(U) = N$ and enlarging the $U$-sum to all of $\Sigma_{k,k}$ gives
\begin{equation}\label{eq:alpha-factored}
\sum_{U:\, N_L(U) = N} |\alpha_U| \le 2 \cdot 2^{-(\ell - 11k)\lambda} \left(\sum_{U \in \Sigma_{k,k}} 2^{-k\delta(U, U_0)}\right) \left(\sum_{W \subseteq T} 2^{-2k(k - \dim W)}\right).
\end{equation}

We now bound the two sums in Eq.~\eqref{eq:alpha-factored}. By symmetry of $\Sigma_{k,k}$, the distance distribution from $U_0$ matches that from $T_e$ in Eq.~\eqref{eq:clifweingartensum}, so using $1 + t \le e^t$ gives
\begin{equation}
\sum_{U \in \Sigma_{k,k}} 2^{-k\delta(U, U_0)} = \sum_{U \in \Sigma_{k,k}} 2^{-k\delta(U, T_e)} = \prod_{j=0}^{k-2}\bigl(1 + 2^{j-k}\bigr) \le \exp\!\left(\sum_{j=0}^{k-2} 2^{j-k}\right) < e^{1/2},
\end{equation}
since $\sum_{j=0}^{k-2} 2^{j-k} = 2^{-2} + \cdots + 2^{-k} < 1/2$. For the second sum, each $(k - q)$-dimensional subspace $W \subseteq T$ is the solution space of $q$ linear equations on $T$, so there are at most $(2^k)^q = 2^{kq}$ such subspaces. For $k \ge 4$,
\begin{equation}
\sum_{W \subseteq T} 2^{-2k(k - \dim W)} \le \sum_{q=0}^k 2^{kq} \cdot 2^{-2kq} = \sum_{q=0}^k 2^{-kq} < \frac{1}{1 - 2^{-k}} \le \frac{16}{15}.
\end{equation}
Since $e^{1/2} \cdot \frac{16}{15} < 2$, Eq.~\eqref{eq:alpha-factored} yields
\begin{equation}
\sum_{U:\, N_L(U) = N} |\alpha_U| \le 4 \cdot 2^{-(\ell - 11k)\lambda}.
\end{equation}
By ket--bra symmetry, the same bound holds for $\sum_{U:\, N_R(U) = N} |\alpha_U|$ for every fixed right defect $N$. Substituting both bounds into Eq.~\eqref{eq:defect-overlaps} (with $p_*^{-1} \le 2$) gives
\begin{equation}
f_\ell(T) \le 2 \cdot 4 \cdot 2^{-(\ell - 11k)\lambda} = 8 \cdot 2^{-(\ell - 11k)\lambda} \le 2^{-(\ell - 12k)\lambda},
\end{equation}
where the last inequality uses $8 = 2^3 < 2^4 \le 2^{k\lambda}$ for $k \ge 4$ and $\lambda \ge 1$. Setting $C = 12$ completes the proof of Proposition~\ref{prop:local}.

\bibliography{biboptimal}

\end{document}